\documentclass[lettersize,journal]{IEEEtran}
\usepackage[final]{changes}
\usepackage{amsmath,amsfonts}
\usepackage{algorithmic}
\usepackage{algorithm}
\usepackage{array}
\usepackage{textcomp}
\usepackage{stfloats}
\usepackage{url}
\usepackage{verbatim}
\usepackage{graphicx}
\usepackage{cite}
\usepackage{tikz,pgfplots}
\pgfplotsset{compat=1.18}
\usetikzlibrary{positioning, shapes, arrows, calc}
\usepackage[font=footnotesize]{caption}
\usepackage[font=footnotesize]{subcaption}
\usepgfplotslibrary{fillbetween}
\usepackage{amsthm}
\usepackage{circuitikz}
\usepackage{multirow} 

\definecolor{color_LN}{rgb}{0 0.4470 0.7410}
\definecolor{color_GG}{rgb}{0.8500 0.3250 0.0980}
\definecolor{color_LR}{rgb}{0.4660 0.6740 0.1880}

\usepackage[none]{hyphenat} 

\usepackage{booktabs}
 \usepackage{amssymb}   
  \usepackage{pifont}    
  \usepackage{array}
\newcommand{\cmark}{\checkmark}
\newcommand{\xmark}{\ding{55}}

\newtheoremstyle{italic-title} 
{} 
{} 
{\normalfont} 
{} 
{\itshape} 
{:} 
{ } 
{} 

\usepackage{tikz}
\usetikzlibrary{arrows.meta}

\newcommand{\sicov}[1]{%
  \begin{tikzpicture}[baseline=-0.5ex, x=1.5cm, y=1cm]
    \fill[black!15] (0.13,-0.09) rectangle (1,0.09);
    \draw[black!60, line width=0.3pt] (0,0) -- (1.5,0);
    \foreach \t in {0,0.5,1,1.5}{\draw[black!60, line width=0.3pt] (\t,-0.06) -- (\t,0.06);}
    #1
  \end{tikzpicture}}
\newcommand{\siseg}[2]{\draw[blue!80!black, line width=1.6pt] (#1,0) -- (#2,0);}
\newcommand{\siarr}[1]{\draw[blue!80!black, line width=1.6pt, -{Latex[length=2mm]}] (#1,0) -- (1.5,0);}

\begin{document}

\title{On the Suitability of the Log-Normal Rician Distribution for Irradiance
Fluctuations in Weakly Turbulent Free-Space Optical Links}

\author{Carmen Álvarez Roa,~\IEEEmembership{Graduate Student Member,~IEEE,} Yunus Can Gültekin,~\IEEEmembership{Member,~IEEE,} \\Cornelis Willem Korevaar, Vincent van Vliet,~\IEEEmembership{Graduate Student Member,~IEEE,}\\
Menno van den Hout,~\IEEEmembership{Member,~IEEE,} Chigo Okonkwo,~\IEEEmembership{Senior Member,~IEEE,}\\ and Alex Alvarado,~\IEEEmembership{Senior Member,~IEEE}
\thanks{
This publication is part of the project BIT-FREE with file number 20348 of the research programme Open Technology Programme which is (partly) financed by the Dutch Research Council (NWO) under the grant https://doi.org/10.61686/QXVNH83935. This research was also supported by the project AI-SUSAT (grant ID OAARE97526) under the AiNed XS Europe research programme, which is (partly) financed by NWO. Additional funding was received from the project Optical Wireless Superhighways: Free photons (FREE) under Grant P19-13, the PhotonDelta National Growth Fund Programme on Photonics, and the European Innovation Council Transition project CombTools under Grant G.A. 101136978. }
\thanks{C. Alvarez Roa, Y. C. Gültekin, C. W. Korevaar, and A. Alvarado are with the Information and Communication Theory Lab, Signal Processing Systems Group, Department of Electrical Engineering, Eindhoven University of Technology, Eindhoven 5600 MB, The Netherlands. V. van Vliet, M. van den Hout, and C. Okonkwo are with the Electro-Optical Communication Group, Casimir Institute, Eindhoven University of Technology (e-mail: c.alvarez.roa@tue.nl)}

}




\maketitle

\begin{abstract}

Accurate modeling of irradiance fluctuations in the weak turbulence regime is essential for the design and performance prediction of free-space optical (FSO) links. This regime is typically modeled with the log-normal (LN) distribution. In this paper, we challenge this assumption and show that the log-normal Rician (LNR) distribution is a better model. 
We experimentally investigate turbulence-induced irradiance fluctuations over a permanent 4.6-km FSO link above the city center of Eindhoven, the Netherlands, for scintillation index (SI) values in the range $0.13<\mathrm{SI}\leq 1$, where experimental comparisons including LNR are limited. We compare LNR with the LN and Gamma-Gamma (GG) distributions.
We introduce a methodology to process and group the measurements. The distribution parameters are then estimated by minimizing either the Kullback--Leibler (KL) divergence or the mean square error (MSE) between the fitted and empirical probability density functions, which also serve as goodness-of-fit metrics.
Going beyond second-order statistics, we also compare the models in terms of skewness and kurtosis, the third- and fourth-order moments.
LNR provides the closest overall agreement with the measurements over the studied SI range, reducing the mean KL divergence by more than 90$\%$ relative to LN and 45$\%$ relative to GG.
LN increasingly overestimates SI, skewness, and kurtosis, failing to capture the tail behavior of the measured distributions, while GG underestimates the kurtosis as SI grows.

\end{abstract}


 \section{Introduction}
\label{Sec:Introduction}

\IEEEPARstart{F}{ree-space} optical (FSO) communications has emerged as a promising complementary technology to radio frequency (RF) links, offering high-capacity point-to-point connectivity through its vast unlicensed bandwidth. Compared to RF systems, FSO promises significantly higher data rates, enhanced security due to narrow beam divergence, low cost, low power consumption, and easy deployment~\cite[Sec.~3.1]{AdvantFSO}. However, the performance of FSO links is strongly impaired by various factors, including atmospheric attenuation, geometric spread, pointing errors, and, most importantly, atmospheric turbulence. The performance of an FSO system can be significantly diminished by turbulence inducing random irradiance fluctuations (scintillation) resulting from beam propagation through the atmosphere~\cite[Sec.~3.3]{AdvantFSO}.

The strength of the atmospheric turbulence is typically quantified through the Rytov variance ($\sigma_\text{R}^2$), where \mbox{$\sigma_\text{R}^2=1$} marks the boundary between the weak and strong regimes~\cite[Sec.~5.2.2]{And05}.
Here, we focus on the weak turbulence regime \mbox{($\sigma_\text{R}^2<1$)}, where the scintillation index (SI), i.e., the normalized variance of the received irradiance, closely approximates the Rytov variance, $\sigma_\text{R}^2\approx \text{SI}$~\cite[Sec.~8]{And05}. Henceforth, SI is used as the reference metric. 
In the weak turbulence regime, irradiance fluctuations are generally accepted to follow the log-normal (LN) distribution (see, e.g.,~\cite[Sec.~5.7]{And05},~\cite{Phillips:81},~\cite[Sec.~III-A]{Farid2007},~\cite[Sec.~II-B]{Paper_using_LN},~\cite[Sec.~2.1]{ESMAIL2021},~\cite[Sec.~II]{Nazari2016}). The Gamma-Gamma (GG) distribution is instead commonly used for strong turbulence ($\sigma_\text{R}^2>1$)~\cite[Sec.~III-A]{Farid2007},~\cite[Sec.~1.1]{VerticalLink_UMA}, and has been validated against numerical and experimental results in that regime~\cite[Sec.~9.10]{And05},~\cite[Sec.~2.3]{Experimental_1km},~\cite{AlH01}. The use of GG in the weak turbulence regime, however, is rare. 
While several other statistical models have also been proposed (e.g., the K-distribution~\cite[Sec.~9.9]{And05}, the Málaga model~\cite[Ch.~8]{Jur11}, or those listed in the Distributions column of Table~\ref{tab:literature}), the LN and GG distributions remain the most widely adopted in the FSO literature, and serve as benchmarks in this work.
 
The LN model is known to have limitations, particularly in capturing the tails of the probability density function (PDF) of the irradiance fluctuations~\cite[Sec.~9.9]{And05}, a shortcoming also reported experimentally in~\cite[Figs.~2--6]{Churnside:89} and~\cite{Michael2009}. Of these tails, the left one is crucial for estimating the fade probability, i.e., the fraction of time the irradiance falls below a prescribed threshold.
Nevertheless, the LN model continues to be widely used in the weak turbulence regime, including previous studies conducted on the same experimental link considered in this paper~\cite{VanVlietOFC,VanVlietECOC}. 

Beyond the LN and GG models, the log-normal Rician (LNR) distribution, also known as Beckmann's PDF~\cite[Sec.~9.9.2]{And05}, offers a third, less commonly employed alternative. LNR explicitly accounts for both a coherent component and a diffuse component of the received optical field, and can be regarded as an extension of the LN model in which the diffuse component follows a Rician-type behavior~\cite{LNR_PDF}. 
The LNR distribution was originally introduced in~\cite{LNR_PDF} and further examined in~\cite{LNR_Table}. Good agreement with simulated irradiance data has been reported across the full range of turbulence conditions~\cite[Figs.~9.28, 9.29]{And05},\cite[Figs.~2--3]{LNR_Table}. The distribution has also been validated against experimental measurements in the strong turbulence regime~\cite{Churnside:89}.
 More recently, the LNR distribution has been adopted as the turbulence model in analytical performance studies of FSO links, e.g., to derive the ergodic capacity and the outage probability in the presence of generalized pointing errors~\cite{Miao2022JLT}, and dedicated estimators for its parameters have been proposed~\cite{Miao2020Access}. However, these works evaluate the LNR channel
either with parameter values chosen a priori or with synthetically generated data, and do not validate the model against measurements. Despite this evidence, the LNR distribution remains considerably less studied than the LN and GG models in the context of terrestrial FSO links, and its experimental validation remains limited.

\begin{table*}[t]

\caption{Experimental and numerical distribution comparison studies of irradiance statistics in FSO links. The gray band in the SI coverage column marks the regime studied in this paper. Quant. GoF: quantitative goodness-of-fit metric; LS: least squares; E: Erlang; EW: exponentiated Weibull; IG: inverse Gaussian; I-K: I-K distribution; +7: seven additional models, including K and I-K; GL: gamma-Laguerre. }

\label{tab:literature}
\centering
\footnotesize
\setlength{\tabcolsep}{2.5pt}
\renewcommand{\arraystretch}{1.15}
 \begin{tabular}{l c c c l c l c c}
\toprule
Reference & Path & SI values & SI coverage & Distributions & LNR & Estimation & Quant. GoF & Moments \\
\midrule
Num. studies~\cite{And05,AlH01,LNR_Table}
  & --- & $\leq0.1,\geq 2$ & \sicov{\siseg{0}{0.1}\siarr{1.45}} & LN, GG, LNR, K & \cmark & --- & \xmark & \xmark \\
\cite{ESMAIL2021}
  & 0.1~km & $\leq 0.025$ & \sicov{\siseg{0}{0.025}} & LN, GG, EW, IG, I-K & \xmark & LS & \cmark{} & \xmark \\
\cite{Experimental_1km}
  & 1~km & $0.05\leq\text{SI}\leq4.6$ & \sicov{\siarr{0.05}} & LN, GG & \xmark & LS & \xmark{} & \xmark \\
\cite{Churnside:89}
  & 0.05--2.4~km & $\leq0.12, \geq 1.3$ & \sicov{\siseg{0}{0.12}\siarr{1.3}} & LNR, I-K & \cmark & 2nd/3rd moments & \xmark{} & \xmark \\
\cite{Michael2009}
  & 5.4~km & $0.04\leq\text{SI}\leq2$ & \sicov{\siarr{0.04}} & GG & \xmark & LS & \xmark{} & \xmark \\
\cite{HranilovicMarkov}
  & 1.87~km & $<0.13$ & \sicov{\siseg{0}{0.13}} & LN, GG, E & \xmark & ML & \xmark{}  & \xmark \\
  \cite{Epple2011}
  & 3.8--16.6~km & $0.2\leq\text{SI}\leq0.8$ & \sicov{\siseg{0.2}{0.8}} & LN, GG & \xmark & Moments / search & \cmark{} & \xmark \\
\cite{McLaren2012}
  & 1.5, 12~km & $0.1\leq\text{SI}\leq4$ & \sicov{\siarr{0.1}} & LN, GG, LNR, +7 & \cmark & LS & \cmark{} & \xmark \\
\cite{Nelson2013}
  & 5.1--17.8~km & $0.07\leq\text{SI}\leq1.08$ & \sicov{\siseg{0.07}{1.08}} & LN, GG, GL & \xmark & Moments & \cmark{} & \xmark \\
\cite{OFC2026}
  & 4.6~km & $0.13<\text{SI}\leq 1$ & \sicov{\siseg{0.13}{1}} & LN, GG & \xmark & ML & \xmark{} & \xmark \\
\midrule
\textbf{This work}
  & 4.6~km & $0.13<\text{SI}\leq 1$ & \sicov{\siseg{0.13}{1}} & LN, GG, LNR & \cmark & KL / MSE & \cmark{}  & \cmark \\
\bottomrule
\end{tabular}

\end{table*}
 

Previous experimental and numerical studies~\cite{ESMAIL2021,HranilovicMarkov,And05,AlH01} have focused primarily on the very weak turbulence regime ($\text{SI} \leq 0.13$). The work in~\cite{Churnside:89} covers both the very weak ($\text{SI} \leq 0.12$) and the strong ($\text{SI} \geq 1.3$) regimes, but not the intermediate range. For $0.13 < \text{SI} \leq 1$, still within the weak turbulence regime, experimental studies have mostly been limited to comparing LN and GG.
Over near-ground rural links of 3.8--16.6~km, GG fitted the measured cumulative distribution functions better than LN, although the fit errors of LN were also small~\cite{Epple2011}. Over shore-to-ship maritime links of 5.1--17.8~km, LN and GG were generally in good agreement with the measured PDFs for near-weak to moderate fluctuations~\cite{Nelson2013}. 
Over a deployed 5.4-km link with SI between about 0.04 and 2, a visual comparison of cumulative distribution functions showed that the tails of the measured irradiance deviate significantly from LN as turbulence strengthens, while GG conforms well~\cite{Michael2009}. However, no quantitative goodness-of-fit metric was used, LN was not directly fitted, and LNR was not considered. 
Over a 1-km path, LN and GG fits at $\text{SI}\in \{0.14,0.57,0.84\}$ showed that the LN-fitted SI increasingly overestimates the measured one as SI grows~\cite[Table~2]{Experimental_1km}. However, these data were collected under moderate-to-strong turbulence, with SI values of 1.3--4.6 for the smallest receive apertures, and the SI was reduced to the weak range by aperture averaging with apertures of 20.6--154~mm~\cite[Tables~1--2]{Experimental_1km}.
Moreover, the quality of the fits was assessed only visually, and LNR was again not considered.
To the best of our knowledge, the only experimental study that compares LNR with LN and GG in this SI range is~\cite{McLaren2012}, where ten PDF models were fitted by least squares to measured data, using the root-mean-square fitting error as goodness-of-fit metric. Over a 1.5-km horizontal ground path, LNR yielded the lowest fitting error across the measured SI range, whereas over a 12-km slant path with 120--150-mm apertures, LN fitted better than LNR for $\text{SI}\gtrsim 0.3$.

Table~\ref{tab:literature} summarizes the experimental and numerical studies that compare several statistical models of the irradiance against measured or simulated data. 
Compared with these studies, this paper provides a systematic, quantitative, and experimental characterization of the LN, GG, and LNR distributions for $0.13 < \text{SI} \leq 1$ over a deployed, horizontal, near-ground FSO communication link.  
The measurements are organized into many aggregated vectors with approximately constant turbulence strength, the distribution parameters are estimated with two criteria whose binned implementation is validated against a sample-based estimation, and, going beyond second-order statistics, the skewness and kurtosis of the fitted models are compared with those of the measurements.
Our results show that the LNR distribution agrees best with the experimental data over most of the considered range of SI, outperforming both LN and GG.

This paper extends our previous work~\cite{OFC2026}, in which we compared the LN and GG distributions over the same link by visually inspecting the fitted PDFs, in four main directions.
First, we consider the LNR distribution as an alternative model here.
Second, we introduce a new methodology for processing and grouping the experimental data, which, while different from that used in~\cite{OFC2026}, does not alter its conclusions and provides a more consistent and systematic framework.
Third, we quantify the accuracy of each distribution using two goodness-of-fit metrics, the Kullback--Leibler (KL) divergence and the mean square error (MSE), and estimate the parameters by minimizing either of them, instead of using maximum likelihood (ML) as in~\cite{OFC2026}.
Fourth, we go beyond second-order statistics and assess the accuracy of each distribution by comparing statistical moments beyond the SI (second order), namely the skewness and kurtosis (third- and fourth-order moments), computed from the fitted models and from the empirical data. Whereas the SI only quantifies the strength of the fluctuations, the skewness measures the asymmetry of the PDF, and the kurtosis how much probability mass lies in its tails, which govern deep fades. To the best of our knowledge, no prior distribution comparison study has assessed these moments (see Table~\ref{tab:literature}).

The paper is organized as follows. Sec.~\ref{Sec:Distributions} introduces the statistical distributions considered in this work to model turbulence-induced irradiance fluctuations. Sec.~\ref{Sec:ExperimentalSetup} describes the experimental setup and the pre-processing of the measured data. Sec.~\ref{Sec:ParamEstimation} presents the parameter estimation and its validation. Experimental results are presented in Sec.~\ref{Sec:Results}, and finally, the main conclusions are summarized in Sec.~\ref{Sec:Conclusions}.

  \vspace{-1ex}
 \section{Statistical Distributions}
\label{Sec:Distributions}

Over the years, numerous statistical models have been proposed to characterize the irradiance fluctuations induced by atmospheric turbulence over a wide range of conditions~\cite[Sec.~9]{And05}. This section introduces the three models considered in this work: the LN and GG distributions, which remain the most widely adopted in the FSO literature, and the LNR distribution, a less commonly employed alternative that explicitly accounts for both a coherent and a diffuse component of the received optical field. Sec.~\ref{Sec:Preliminaries} first defines the quantities used throughout the paper: the SI, the skewness and kurtosis, and the two measures of discrepancy between PDFs, namely the KL divergence and the MSE. Sec.~\ref{Sec:StudiedDistributions} then presents, for each distribution, its PDF, the parameters that define it, and its SI as a function of those parameters.
 
\subsection{Preliminaries}
\label{Sec:Preliminaries}
 
Throughout this paper, $I$ denotes the normalized irradiance fluctuations, modeled as a continuous random variable with PDF $f_I(i)$, $i>0$, mean $\mu=\mathbb{E}[I]$, and variance $\sigma^2=\operatorname{Var}[I]$, where $\mathbb{E}[\cdot]$ denotes the expectation operator.\footnote{Modeling the measured power samples as realizations of a random variable $I$ with a given PDF implicitly assumes that they are independent and identically distributed (i.i.d.). Sec.~\ref{Sec:DataPreprocessing} describes how the measured data are processed so that the samples are approximately identically distributed (via grouping) and approximately independent (via undersampling).}
Without loss of generality, we assume $\mu=1$: if $\tilde I$ denotes the irradiance before normalization, then $I=\tilde I/\mathbb{E}[\tilde I]$. This normalization is a scale transformation, under which the SI, skewness, and kurtosis (defined below) are unchanged, since they are scale-free moments.
For a parametric distribution, we write $f_I(i;\boldsymbol{\theta})$ to denote the PDF with parameter vector $\boldsymbol{\theta}$ that collects the parameters of the distribution.
 
The scintillation index is defined as the normalized variance of $I$~\cite[Sec.~5.7.2]{And05},
\begin{equation}
    \mathrm{SI} \triangleq \frac{\sigma^2}{\mu^2} = \frac{\mathbb{E}[I^2]}{\mu^2}-1.
    \label{eq:SI_def}
\end{equation}
Under the unit-mean assumption, $\mathrm{SI}=\sigma^2=\mathbb{E}[I^2]-1$. In Sec.~\ref{Sec:StudiedDistributions}, the SI is given as a function of the parameters of each distribution. These relations are used to initialize the parameter estimation in Sec.~\ref{Sec:ParamEstimation}, and they are the only ones needed there. This is why no analogous expressions are given for the skewness and kurtosis.

In this paper, we also go beyond the SI, which is a second-order moment, and consider the third- and fourth-order standardized moments of $I$, namely the skewness and kurtosis~\cite{decarlo1997kurtosis},
\begin{equation}
    \mathrm{Sk} \triangleq \frac{\mathbb{E}\big[(I-\mu)^3\big]}{\sigma^{3}}, \qquad
    \mathrm{Ku} \triangleq \frac{\mathbb{E}\big[(I-\mu)^4\big]}{\sigma^{4}}.
    \label{eq:skew_kurt_def}
\end{equation}
The skewness measures the asymmetry of the PDF. The kurtosis, here in its nonexcess form (equal to $3$ for a Gaussian distribution), measures how much probability mass lies in the tails of the PDF.
 
Finally, we define the two measures of discrepancy between two PDFs $p$ and $q$ used in this paper. In the following sections, $p$ is the empirical PDF of the measurements and $q$ is a model PDF $f_I(i;\boldsymbol{\theta})$. Both measures serve two purposes: the parameter vector $\boldsymbol{\theta}$ is estimated by minimizing them, and they quantify the goodness of fit of each model.

The first measure is the KL divergence,
\begin{equation}
    D_\text{KL}(p\,\|\,q) \triangleq \int_0^\infty p(i)\ln\frac{p(i)}{q(i)}\,\mathrm{d}i.
    \label{eq:KL_def}
\end{equation}
By convention, the integrand in~\eqref{eq:KL_def} is zero whenever $p(i)=0$; for the distributions considered in this paper, $q(i)>0$ for all $i>0$, so~\eqref{eq:KL_def} is well defined. 
The KL divergence is nonnegative and, for continuous PDFs, vanishes if $p=q$. Because it depends on the ratio $p/q$, it is sensitive to relative mismatches, including in the low-probability tails.
 
The second measure is the MSE. Unlike the KL divergence, the MSE between two PDFs has no canonical form. A general formulation is the weighted integrated squared error $\int (p(i)-q(i))^2\, w(i)\,\mathrm{d}i$, where $w$ is a nonnegative weight function~\cite[Sec.~3]{Hall1992}. The unweighted case $w=1$ is the classical integrated squared error~\cite[Sec.~3.1.2]{silverman1986density}. A discrete, unweighted version, i.e., a sum of squared differences over the bins of a histogram, has been used to assess irradiance models in FSO links~\cite[Eq.~(9)]{ESMAIL2021}. In this paper, for two positive constants $a<b$, we use $w(i)=1/\big(i\ln(b/a)\big)$ on $[a,b]$, i.e.,
\begin{equation}
    \mathrm{MSE}(p,q) \triangleq \frac{1}{\ln(b/a)}\int_{a}^{b} \big(p(i)-q(i)\big)^2\,\frac{\mathrm{d}i}{i},
    \label{eq:MSE_def}
\end{equation}
where $a$ and $b$ are set to the minimum and maximum of the measured samples (Sec.~\ref{Sec:BinningBasedAnalysis}). The MSE is nonnegative and, for continuous PDFs, vanishes if $p=q$ on $[a,b]$.
With the change of variable $u=\ln i$, \eqref{eq:MSE_def} becomes the average of $\big(p(e^u)-q(e^u)\big)^2$ over $u\in[\ln a,\ln b]$: the factor $1/i$ weights the squared difference uniformly on a logarithmic irradiance axis, and the factor $1/\ln(b/a)$, the inverse of the length of this interval, normalizes the average.

Unlike the KL divergence in~\eqref{eq:KL_def}, which is invariant under such a change of variable, the MSE depends on the axis over which the PDFs are compared, so the weighting must be chosen. We use the logarithmic weighting in~\eqref{eq:MSE_def} for two reasons. First, the measured irradiance spans several orders of magnitude, and the left tail, which governs deep fades, occupies only a small fraction of the linear axis; with $w=1$, the MSE would be dominated by the region around the peak and would be nearly insensitive to the left tail. 
Second, with the logarithmically spaced bins of Sec.~\ref{Sec:BinningBasedAnalysis}, the equally weighted average over bins in~\eqref{eq:MSE} (Sec.~\ref{Sec:BinningBasedAnalysisMetrics}) is a direct discretization of~\eqref{eq:MSE_def}. Even with this weighting, the MSE penalizes absolute rather than relative differences, and it is therefore less sensitive than the KL divergence to mismatches in the low-probability tails.

\subsection{Studied Distributions}
\label{Sec:StudiedDistributions}
 
\paragraph{Log-normal Distribution}

For weak turbulence, the PDF of $I$ is typically modeled using the LN distribution~\cite{Phillips:81}, characterized by the log-scale parameter $\delta$~\cite{Niu12} and the log-variance $\sigma_\text{LN}^2$~\cite[Sec.~2.5.1]{Andrews2001LaserBS}. Under the unit-mean assumption, $\mathbb{E}[I]=\exp(\delta+\sigma_\text{LN}^2/2)=1$, so that $\delta=-\sigma_\text{LN}^2/2$ and the PDF reads
\begin{equation}
    f_I(i;\sigma_\text{LN}^2)=\frac{1}{i\sqrt{2\pi\sigma_\text{LN}^2}}\exp{\left(-\frac{\big(\ln(i)+\sigma_\text{LN}^2/2\big)^2}{2\sigma_\text{LN}^2}\right)}.
    \label{eq:fha_LN}
\end{equation}
The LN distribution is fully defined by a single parameter, $\boldsymbol{\theta}=\sigma_\text{LN}^2$, the log-variance of $I$,
\begin{equation}
    \sigma_\text{LN}^2=\operatorname{Var}[\ln(I)].
    \label{eq:sigma_LN_def}
\end{equation}
For this distribution of $I$, the SI can be written as
\begin{equation}
    \mathrm{SI} = \exp(\sigma_\text{LN}^2) - 1.
    \label{eq:SI_LN}
\end{equation}

\paragraph{Gamma-Gamma Distribution}

The GG distribution models the irradiance fluctuations as the product of two independent Gamma-distributed random variables, associated with large-scale and small-scale turbulent eddies, respectively. Following \cite{AlH01}, the PDF of $I$ is written as  
\begin{equation}
\label{eq:GG_pdf}
    f_{I}(i;\alpha,\beta) = \frac{2 (\alpha \beta)^{\frac{\alpha + \beta}{2}}}{\Gamma(\alpha) \Gamma(\beta)}
        i^{\frac{\alpha + \beta}{2}-1} K_{\alpha-\beta} \Big( 2 (\alpha \beta i)^{1/2} \Big).
\end{equation}

In ~\eqref{eq:GG_pdf}, $K_{\alpha-\beta}(\cdot)$ is the modified Bessel function of the second kind, $\Gamma(\cdot)$ is the Gamma function, $\alpha$ represents the effective number of large-scale cells of the scattering process, and $\beta$ the effective number of small-scale cells~\cite{And05}. The GG distribution is defined by two parameters, $\boldsymbol{\theta}=(\alpha,\beta)$, with $\alpha,\beta>0$.
Since $K_\nu = K_{-\nu}$, the pairs $(\alpha,\beta)$ and $(\beta,\alpha)$ describe the same distribution. Without loss of generality, in this paper we assume $\alpha\ge\beta$ when reporting parameter values. 
For this distribution of $I$, the SI can be written as
\begin{equation}
  \mathrm{SI}=\frac{1}{\alpha}+\frac{1}{\beta}+\frac{1}{\alpha\beta}.
  \label{eq:SI_GG}
\end{equation}

\paragraph{Log-normal Rician Distribution}

The LNR distribution extends the LN model by explicitly accounting for a coherent component in addition to the turbulence-induced diffuse component of the irradiance~\cite{LNR_PDF}. 
Following \cite{LNR_PDF}, $I$ follows a LNR distribution with PDF
\begin{align}
    \nonumber
    f_I(i;r,\sigma_z^2)=\frac{(1+r)e^{-r}}{\sqrt{2\pi}\sigma_z}\int_0^\infty \frac{1}{z^2}I_0 \left( 2 \left[ \frac{(1+r)r}{z}i\right]^{1/2} \right) \\ \cdot  \exp{\left( -\frac{1+r}{z}i - \frac{1}{2 \sigma_z^2} \left( \ln{z} +\frac{1}{2}\sigma_z^2\right)^2  \right)}\,\mathrm{d}z,
    \label{pdf_LNR}
\end{align}
where $r$ is the coherence parameter and $I_0(\cdot)$ is the zero-order modified Bessel function of the first kind. The integration variable $z$ runs over the realizations of $Z$, a unit-mean log-normal random variable with log-variance
\begin{equation}
    \sigma_z^2=\operatorname{Var}[\ln Z],
    \label{eq:sigma_z_def}
\end{equation}
which models the irradiance modulation induced by large-scale turbulence. Conditioned on $Z=z$, the irradiance follows a normalized Rician-intensity distribution, and~\eqref{pdf_LNR} results from averaging over $Z$. The unit-mean constraint on $Z$ is what produces the $\ln z + \sigma_z^2/2$ term in~\eqref{pdf_LNR}.

The LNR distribution in~\eqref{pdf_LNR} is defined by two parameters, $\boldsymbol{\theta}=(r,\sigma_z^2)$.
Unlike~\eqref{eq:fha_LN} and~\eqref{eq:GG_pdf}, which involve only elementary and standard special functions, the integral in~\eqref{pdf_LNR} does not reduce to standard special functions.
For this distribution of $I$, the SI can be written as~\cite[Sec.~3]{LNR_PDF}
\begin{equation}
   \mathrm{SI}=
    \frac{r^2+4r+2}{(r+1)^2}\exp(\sigma_z^2)-1.
    \label{eq:SI_LNR}
\end{equation}

The SI alone does not uniquely determine the parameters of the two-parameter models. For LN, the SI fixes $\sigma_\text{LN}^2$ uniquely via~\eqref{eq:SI_LN}. For GG and LNR, in contrast,~\eqref{eq:SI_GG} and~\eqref{eq:SI_LNR} define a one-parameter family of parameter pairs $(\alpha,\beta)$ and $(r,\sigma_z^2)$, respectively, for each SI value. This is why the initialization of the parameter estimation requires an additional rule (Sec.~\ref{Sec:ParamEstimation}).
The extra degree of freedom also allows the GG and LNR distributions to fit the shape of the PDF without being tied to a single SI value, whereas the single parameter of the LN distribution is uniquely determined by the SI (see Sec.~\ref{Sec:ResultsMoments}).

 \vspace{-1ex}
 \section{Experimental Setup and Data Pre-Processing}
\label{Sec:ExperimentalSetup}
 
\subsection{Experimental Setup}
\label{Sec:Setup}

\begin{figure}[t]
    \centering
     \includegraphics[width=0.7\linewidth]{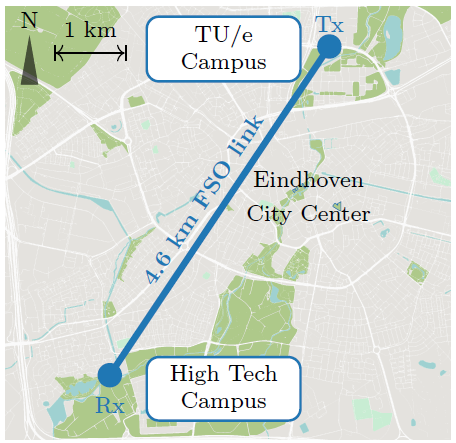}
    \caption{Map of the FSO link connecting TU/e and the HTC over 4.6 km.}
    \label{FigLink}
\end{figure}

A permanent FSO link connects the Eindhoven University of Technology (TU/e) with the High Tech Campus (HTC), over a distance of 
$4.6$~km directly above the city center of Eindhoven, the Netherlands, as illustrated in Fig.~\ref{FigLink}.
The link is deployed at a low altitude, approximately $40$~m above ground level.
For a given turbulence strength, longer propagation paths accumulate larger irradiance fluctuations, which allows the present study to reach scintillation levels of $0.13<\mathrm{SI}\le 1$.

At both ends of the link, the optical terminals, developed by our industrial partner Aircision, couple light from a single-mode fiber (SMF) into free space and from free space back into fiber, without optical-electrical-optical conversion. The terminals have a 60-mm aperture, a nominal transmitted beam diameter of 43 mm, and a full-angle divergence of 140~µrad, and the measurements were taken at 1542 nm in the TU/e-to-HTC direction. At the receiver, the light is coupled into an SMF, and a closed-loop tip-tilt correction continuously maximizes the fiber-coupled power.

The quantity measured in this work is therefore not the irradiance incident on the receiver, but the optical power coupled into the SMF. Following common practice, we nevertheless refer to its normalized fluctuations as irradiance fluctuations and model them with the random variable $I$ of Sec.~\ref{Sec:Preliminaries}. Two effects distinguish the fiber-coupled power from the irradiance at a point. First, the power is collected over the 60-mm receive aperture, which averages the irradiance fluctuations (aperture averaging). Since the aperture is smaller than the Fresnel zone, $\sqrt{\lambda L}\approx 84$~mm, this averaging is moderate. Moreover, coupling into an SMF acts as a spatial filter, so that the fiber-coupled power behaves as if collected by a smaller aperture~\cite{Nelson2013}. Second, residual pointing errors and wavefront distortions reduce the coupling efficiency into the fiber~\cite[Sec.~6.1]{vanVlietThesis}, and thus introduce additional fades on top of the turbulence-induced fluctuations. The measured fluctuations therefore reflect the combined effect of atmospheric turbulence, aperture averaging, terminal tracking, and free-space-to-fiber coupling.
A comprehensive description of the testbed can be found in~\cite[Sec.~6.1]{vanVlietThesis} and~\cite[Sec.~II]{JournalVincent}.

The received optical power, after fiber coupling, was monitored with a high-speed power meter sampling at 10~kSa/s, recorded in traces as part of a larger measurement campaign. The results presented in this paper are based on a 30-hour subset of this campaign, recorded on 14–15 October 2024. This subset corresponds to weak-to-strong turbulence conditions ($\text{SI}<4$). From this 30-hour subset, the data with \mbox{$0.13< \text{SI} \leq 1$} are subsequently selected for the analysis.
  
\subsection{Data Pre-Processing}
\label{Sec:DataPreprocessing}
 
In what follows, the pre-processing of the experimental data is described. Its goal is to take a very long record of power samples and extract sets of samples that are long enough to provide sufficient statistics for a reliable estimation of the empirical PDF, short enough not to mix different channel conditions, and approximately independent, as required to model them as realizations of $I$. The pre-processing procedure consists of three steps. First, a grouping rule organizes the acquired samples into consistent measurement sets with approximately constant turbulence strength. Second, the coherence time $T_\text{c}$ of the channel is estimated, and each measurement set is subdivided into windows of width $T_\text{c}$, so that the samples within each window belong to the same channel, with the attenuation assumed to remain constant over that interval. Finally, an undersampling procedure keeps one sample per window to obtain approximately independent samples, which justifies modeling them as independent realizations of the random variable $I$ introduced in Sec.~\ref{Sec:Preliminaries}.
Compared to our previous work~\cite{OFC2026}, the grouping rule and the estimation of $T_\text{c}$ for windowing constitute the main methodological differences, while the underlying data remain the same.
 
The measurement is a vector $\boldsymbol{P}=(P[0],\dots,P[N_\text{tot}-1])$ of received power samples in linear scale (converted from the dBm readings of the power meter), acquired at the sampling interval $T_\text{s}=100$~µs over the 30-hour measurement campaign. Since the data acquisition is not continuous, the number of samples available within a given time interval varies. Furthermore, a realignment procedure is performed every 30 minutes, lasting approximately 4 minutes. The data recorded during these periods are discarded.

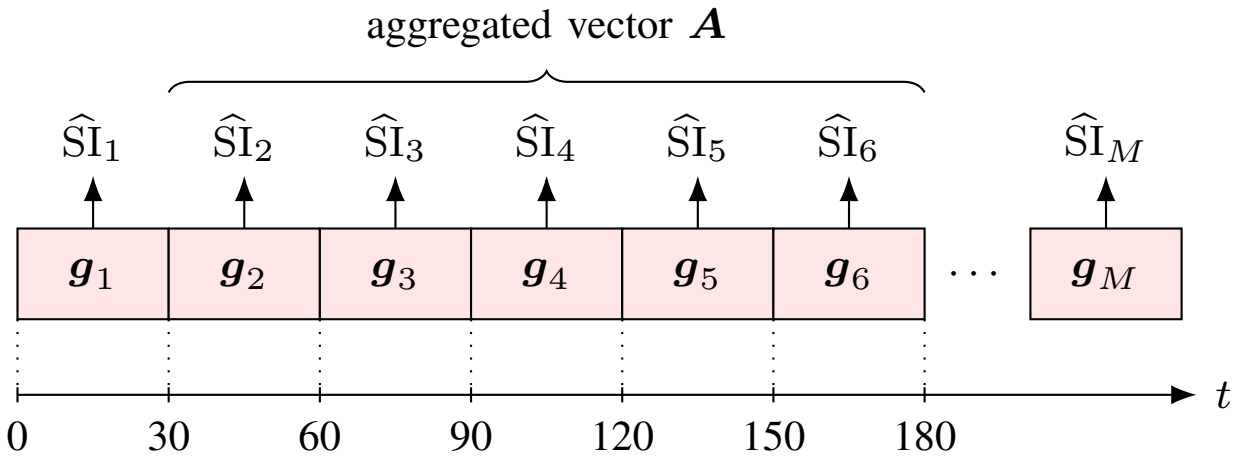
\begin{figure}[t]
    \centering
\begin{tikzpicture}[font=\footnotesize, >=Latex]
  \def\w{1.0}
  \foreach \n/\i in {0/1,1/2,2/3,3/4,4/5,5/6}{
    \draw[fill=red!10](\n*\w,0) rectangle (\n*\w+\w,0.6);
    \node at (\n*\w+0.5*\w,0.3) {$\boldsymbol{g}_{\i}$};
    \draw[->] (\n*\w+0.5*\w,0.6) -- (\n*\w+0.5*\w,0.95);
    \node at (\n*\w+0.5*\w,1.2) {$\widehat{\mathrm{SI}}_{\i}$};
  }
  \node at (6*\w+0.35,0.3) {$\cdots$};
  \draw[fill=red!10](6*\w+0.7,0) rectangle (7*\w+0.7,0.6);
  \node at (6.5*\w+0.7,0.3) {$\boldsymbol{g}_M$};
  \draw[->] (6.5*\w+0.7,0.6) -- (6.5*\w+0.7,0.95);
  \node at (6.5*\w+0.7,1.2) {$\widehat{\mathrm{SI}}_M$};
  \draw[decorate,decoration={brace,amplitude=4pt}] (1*\w,1.5) -- (6*\w,1.5)
    node[midway,above=5pt] {aggregated vector $\boldsymbol{A}$};
  \draw[->] (0,-0.5) -- (7.8,-0.5) node[right] {$t$};
  \foreach \n/\lab in {0/0,1/30,2/60,3/90,4/120,5/150,6/180}{
    \draw[dotted] (\n*\w,0) -- (\n*\w,-0.5);
    \draw (\n*\w,-0.45) -- (\n*\w,-0.55);
    \node[below] at (\n*\w,-0.55) {\lab};
  }
\end{tikzpicture}
    \caption{Grouping rule. The power vector is divided into 30-s groups $\boldsymbol{g}_m$, each with an SI value $\widehat{\mathrm{SI}}_m$ computed from its samples. Consecutive groups whose SI values satisfy~\eqref{SIrule} and that span at least 150~s form an aggregated vector $\boldsymbol{A}=[\boldsymbol{g}_{s_1},\ldots,\boldsymbol{g}_{s_k}]$ (here, $\boldsymbol{g}_2,\dots,\boldsymbol{g}_6$). Time is in seconds.}
    \label{Fig:Grouping}
\end{figure}

The remaining data are divided into groups $\boldsymbol{g}_m$, \mbox{$m=1,\dots,M$}, each corresponding to a 30-s time interval $[t^{\text{start}}_m,t^{\text{end}}_m]$, as illustrated in Fig.~\ref{Fig:Grouping}. Due to the discontinuous acquisition, each group contains a variable number of power samples, rather than a fixed number of samples. The SI of the $m$th group is its sample SI,
\begin{equation}
\widehat{\mathrm{SI}}_m=\frac{\frac{1}{N_m}\sum_{j=0}^{N_m-1} g_m[j]^2}{\left(\frac{1}{N_m}\sum_{j=0}^{N_m-1} g_m[j]\right)^2}-1,
\label{eq:SI_empirical}
\end{equation}
where $N_m$ is the number of samples of $\boldsymbol{g}_m$. Eq.~\eqref{eq:SI_empirical} is the sample counterpart of~\eqref{eq:SI_def}, and the same estimator is applied to the aggregated vectors defined below.
 
A single 30-s group does not contain enough independent samples, whereas an arbitrarily long segment may mix different turbulence conditions. Consecutive groups are therefore aggregated to gather enough samples while the turbulence strength remains approximately constant. Groups are added one by one as long as their SI values satisfy
\begin{equation}
\max_{j=1,\dots,k} \widehat{\mathrm{SI}}_{s_j} - \min_{j=1,\dots,k} \widehat{\mathrm{SI}}_{s_j} \leq 0.1,
\label{SIrule}
\end{equation}
where $0.1$ is a heuristic threshold that ensures that the turbulence strength, as measured by the SI, varies by at most $0.1$ within the aggregated vector. The resulting aggregated vector is the concatenation $\boldsymbol{A}=[\boldsymbol{g}_{s_1},\dots,\boldsymbol{g}_{s_k}]$ of groups with consecutive indices $s_1<s_2<\cdots<s_k\leq M$. Once the condition~\eqref{SIrule} is violated by the addition of a new group, the current aggregation is terminated.
The aggregated vector is retained only if it spans at least $150$~s, i.e., $t^{\text{end}}_{s_k}-t^{\text{start}}_{s_1}\geq 150$~s. Otherwise, it is discarded. This minimum duration is chosen such that every retained vector yields enough independent samples after the undersampling described below: for the coherence times observed in the data ($T_\text{c}$ between 6.2 and 30.2~ms), each retained vector contains at least 3725 independent samples.\footnote{Because the acquisition is not continuous, an aggregated vector spanning 150~s contains fewer samples than a continuous 150-s record. The minimum number of independent samples is therefore below $150~\text{s}/30.2~\text{ms}\approx 4967$.}
 In what follows, $N$ denotes the number of samples of an aggregated vector, written as $\boldsymbol{A}=(A[0],\ldots,A[N-1])$.
 
\begin{figure}[t]
        \centering
        \begin{tikzpicture}[font=\footnotesize,x=0.95cm]

\draw[thick, fill=red!10] (0,0) rectangle (8.5,1.2);

\draw[thick] (2.5,0) -- (2.5,1.2);
\draw[thick] (5,0) -- (5,1.2);
\draw[thick] (6,0) -- (6,1.2);

\node[align=center, font=\scriptsize] at (1.25,0.6) {${\color{red}A[0]}, \ldots,$\\[0.5mm]$A[L-1]$};
\node[align=center, font=\scriptsize] at (3.75,0.6) {${\color{red}A[L]}, \ldots,$\\[0.5mm]$A[2L-1]$};
\node at (5.5,0.6) {$\ldots$};
\node[align=center, font=\scriptsize] at (7.25,0.6) {${\color{red}A[N-L]}, \ldots,$\\[0.5mm]$A[N-1]$};

\draw[thick,->] (0,-0.5) -- (8.7,-0.5) node[right] {$t$};
\foreach \x/\l in {0/{$0$}, 2.5/{$T_\text{c}$}, 5/{$2T_\text{c}$}, 8.5/{$\frac{N}{L}T_\text{c}$}} {
    \draw (\x,-0.6) -- (\x,-0.4);
    \node[below] at (\x,-0.6) {\l};
}

\draw[black, thick, decorate, decoration={brace, amplitude=5pt}]
    (0,2.2) -- (8.5,2.2)
    node[midway, above=6pt] {aggregated vector $\boldsymbol{A}$ };
    
\foreach \a/\b/\t in {0/2.5/{Window 1}, 2.5/5/{Window 2}, 6/8.5/{Window $\frac{N}{L}$}} {
    \draw[black, thick, decorate, decoration={brace, amplitude=4pt}] (\a,1.3) -- (\b,1.3)
        node[midway, above=5pt, text=black] {\t};
}

\end{tikzpicture}
        \vspace{-2.5ex}
    \caption{Subdivision of an aggregated vector into nonoverlapping windows of duration $T_\text{c}$.}
    \label{Fig:I_sampling}
\end{figure}
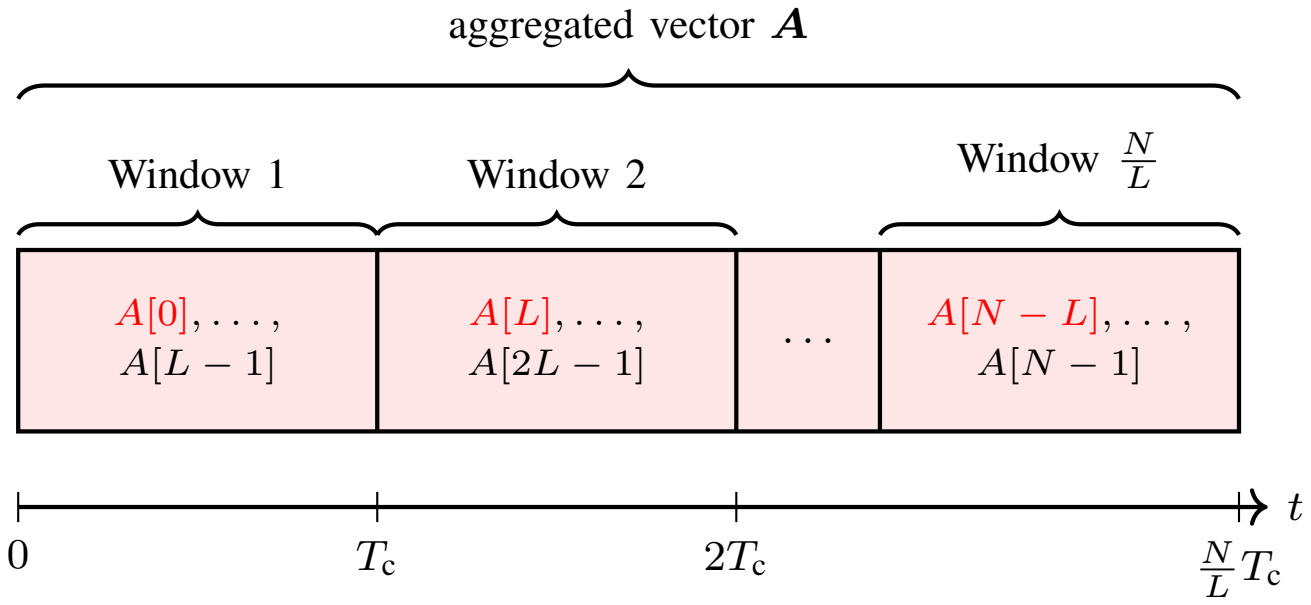

Consecutive samples of an aggregated vector are strongly correlated, since the channel changes slowly compared with the sampling interval $T_\text{s}$. To obtain approximately independent samples, each aggregated vector is divided into $ N/L$ consecutive nonoverlapping windows of $L$ samples, whose duration equals the coherence time $T_\text{c}=L\,T_\text{s}$ of the channel, and only the first sample of each window is kept (Fig.~\ref{Fig:I_sampling}). The retained samples are thus separated by $T_\text{c}$. The coherence time is estimated, for each aggregated vector, from the normalized autocorrelation of the power fluctuations. To this end, the mean power is removed to isolate the fluctuations,
\begin{equation}
\tilde{A}[n] = A[n] - \overline{A},
\end{equation}
where $\overline{A}=\frac{1}{N}\sum_{n=0}^{N-1} A[n]$ is the sample mean of the aggregated vector. The normalized autocorrelation of the power fluctuations is
\begin{equation}
R[k] = \frac{\sum_{n=0}^{N-1-k} \tilde{A}[n] \tilde{A}[n+k]}{\sum_{n=0}^{N-1} \tilde{A}[n]^2}, \quad k = 0,1,\dots,N-1,
\end{equation}
where $k$ is the discrete time lag in samples, so that $R[0]=1$. Following~\cite[Sec.~IV-B]{HranilovicMarkov}, we define $T_\text{c}$ as the time lag at which the normalized autocorrelation decays to $1/e\approx 0.3679$. If $k_\text{c}$ denotes the sample index at which $R[k_\text{c}] \approx 1/e$, then
\begin{equation}
T_\text{c} = k_\text{c} \cdot T_\text{s},
\end{equation}
and the window length is $L=k_\text{c}$ samples.
 
We treat the retained samples, separated by $T_\text{c}$, as independent, an additional modeling assumption that is standard for processes at separations beyond the correlation time, and that allows us to invoke the i.i.d.\ assumption of Sec.~\ref{Sec:Preliminaries}.

The retained samples $A[0], A[L], \ldots$ are normalized by their sample mean $\overline{A}_\text{US}=\frac{L}{N}\sum_{q=1}^{N/L} A[(q-1)L]$, which enforces the unit-mean assumption of Sec.~\ref{Sec:Preliminaries},
\begin{equation}
I_q=\frac{A[(q-1)L]}{\overline{A}_\text{US}},\qquad q=1,\dots,N/L.
\label{eq:Iq}
\end{equation}

From here on, the time index is dropped: since the retained samples are modeled as i.i.d. realizations of $I$, their order carries no information, and we refer to them as the collection $\{I_q\}_{q=1}^{N/L}$, which is used throughout the remainder of this work to estimate the PDF of $I$.
 

 Finally, each aggregated vector $\boldsymbol{A}$ is characterized by its sample SI, $\widehat{\mathrm{SI}}(\boldsymbol{A})$, obtained by applying~\eqref{eq:SI_empirical} to all $N$ samples of $\boldsymbol{A}$, i.e., before undersampling.
 Independent samples are required to estimate the PDF, but not to estimate the SI, so all samples are used for the latter.

 \vspace{-1ex}
 \section{Parameter Estimation and Validation}
\label{Sec:ParamEstimation}
 
This section describes how the parameter vector $\boldsymbol\theta$ of the LN, GG, and LNR distributions (Sec.~\ref{Sec:Distributions}) is estimated from the independent, normalized samples $\{I_q\}$ of Sec.~\ref{Sec:DataPreprocessing}, and how the estimation is validated. Unlike our previous work~\cite{OFC2026}, where we used ML estimation, here $\boldsymbol\theta$ is estimated by minimizing either the KL divergence~\eqref{eq:KL_def} or the MSE~\eqref{eq:MSE_def} between the empirical and fitted PDFs. These two quantities also serve as goodness-of-fit metrics.
The section follows the sequence of steps involved. First, the binning approach used to compare the empirical and fitted PDFs is described. Second, the binned estimates of the KL divergence and the MSE are introduced as both cost functions and goodness-of-fit metrics. Third, the optimization procedure and its initialization are presented. Finally, the binning approach is validated against ML estimation.

\subsection{Logarithmic Binning}
\label{Sec:BinningBasedAnalysis}
 
Both metrics are estimated from the samples over a common set of $B=50$ bins. This number balances the resolution of the PDF against the number of samples per bin. Let $i_\text{min}$ and $i_\text{max}$ denote the minimum and maximum of the $N/L$ measured samples $\{I_q\}$. The bins partition the interval $[i_\text{min},i_\text{max}]$ and are delimited by $B+1$ edges $e_0<e_1<\dots<e_{B}$ that are logarithmically spaced, i.e., $e_l=i_\text{min}\,(i_\text{max}/i_\text{min})^{l/B}$. The $l$th bin is $[e_{l-1},e_l)$, with width $\Delta i_l=e_l-e_{l-1}$ and center $i_l$. Its center is the arithmetic mean of its edges, $i_l=(e_{l-1}+e_l)/2$.
Compared with the linearly spaced bins used in~\cite{OFC2026}, the widths $\Delta i_l$ are smaller at low $i$ and larger at high $i$. For the same number of bins, this gives a higher resolution in the low-irradiance tail than linear spacing. 
 
The empirical PDF is the normalized histogram of the $N/L$ independent samples of $I$. Let $n_l$ be the number of samples falling in the $l$th bin. The empirical bin probability and the empirical PDF at $i_l$ are
\begin{equation}
\hat p_l=\frac{n_l}{N/L},\qquad \hat f_I(i_l)=\frac{\hat p_l}{\Delta i_l}.
\label{Eq:P_and_f_empirical}
\end{equation}
The fitted PDF is approximated within each bin by its value at the bin center, and the bin probabilities are renormalized so that they sum to one,
\begin{equation}
p_l(\boldsymbol\theta)=\frac{f_I(i_l;\boldsymbol\theta)\,\Delta i_l}{\sum_{k=1}^{B} f_I(i_k;\boldsymbol\theta)\,\Delta i_k}.
\label{eq:fitted_bins}
\end{equation}
The fitted distribution is therefore the model restricted to the measured range $[i_\text{min},i_\text{max}]$ and evaluated on the bins.
 
\subsection{Binned KL Divergence and MSE}
 \label{Sec:BinningBasedAnalysisMetrics}
The binned estimate of the KL divergence~\eqref{eq:KL_def} between $\hat f_I$ and $f_I(\cdot\,;\boldsymbol\theta)$ is
\begin{equation}
D_{\mathrm{KL}}\left(\hat f_I \,\|\, f_I(\cdot\,;\boldsymbol\theta)\right) = \sum_{l=1}^{B} \hat p_l \ln \frac{\hat p_l}{p_l(\boldsymbol\theta)},
\label{eq:KLdiv}
\end{equation}
where $\hat p_l$ and $p_l(\boldsymbol\theta)$ are given by~\eqref{Eq:P_and_f_empirical} and~\eqref{eq:fitted_bins}. The binned estimate of the MSE~\eqref{eq:MSE_def} is computed from the PDF values at the $B$ bin centers,
\begin{equation}
\mathrm{MSE}\left(\hat f_I,\, f_I(\cdot;\boldsymbol\theta)\right) = \frac{1}{B}\sum_{l=1}^{B} \left(\hat f_I(i_l) - \frac{p_l(\boldsymbol\theta)}{\Delta i_l}\right)^2,
\label{eq:MSE}
\end{equation}
which, since the bins are logarithmically spaced, discretizes~\eqref{eq:MSE_def}.
  
\begin{figure}[t]
    \centering
    \begin{subfigure}[t]{\columnwidth}
        \centering
        \definecolor{colLN}{rgb}{0,0.45,0.74}
\definecolor{colGG}{rgb}{0.85,0.2,0.15}
\definecolor{colLR}{rgb}{0.1,0.6,0.2}

\begin{tikzpicture}
\begin{semilogxaxis}[
    width=1\textwidth,
    height=2in,
     label style={font=\small},
    tick label style={font=\small},
    xlabel={$i$},
    ylabel={Bin probability},
    ymin=0,
    ymax=0.12,
    xmax=4,
    xmin=0.01,
    grid=major,
    grid style={gray!25},
    legend cell align=left,
     ylabel shift=-0.8ex,
     ymode=log,
     ymin=1e-5,
     ymax=0.3,
     xmin=0.0336,
     xmax=3.62
]





\addplot[ybar interval, fill=gray!25, draw=black, line width=0.3pt]
    table[x index=0, y index=1] {./txtData/Logspace/Probabilities_p_50bins/Emp.txt};\label{pemp}

\addplot[colLN, mark=o, mark size=1.2pt, line width=0.5pt]
    table[x index=0, y index=1] {./txtData/Logspace/Probabilities_p_50bins/LN.txt};\label{pLN}

\addplot[colGG, mark=square, mark size=1.2pt, line width=0.5pt]
    table[x index=0, y index=1] {./txtData/Logspace/Probabilities_p_50bins/GG.txt};\label{pGG}

\addplot[colLR, mark=triangle, mark size=1.4pt, line width=0.5pt]
    table[x index=0, y index=1] {./txtData/Logspace/Probabilities_p_50bins/LR.txt};\label{pLR}

\node [draw, fill=white, anchor=south west, font=\footnotesize]
    at (axis cs:0.4,6e-5) {\shortstack[l]{
    \ref{pemp} $\hat p_l$\\
    \ref{pLN} $p_l(\boldsymbol{\theta}^\star_\text{LN})$\\
    \ref{pGG} $p_l(\boldsymbol{\theta}^\star_\text{GG})$\\
    \ref{pLR} $p_l(\boldsymbol{\theta}^\star_\text{LNR})$}};

\end{semilogxaxis}


\end{tikzpicture}
    \end{subfigure}
 
 
    \begin{subfigure}[t]{\columnwidth}
        \centering
        \begin{tikzpicture}
\begin{loglogaxis}[
    width=1\textwidth,
    height=1.4in,
     label style={font=\small},
    tick label style={font=\small},
    xlabel={$i$},
    ylabel={$\Delta i_l$},
    grid=major,
    grid style={gray!25},
     ylabel shift=-1ex,
         xmin=0.0336,
     xmax=3.62
]

    \addplot[black, only marks, mark=*, mark size=0.8pt]
    table[x index=0, y index=1] {./txtData/Logspace/Probabilities_p_50bins/widths.txt};

\end{loglogaxis}
\end{tikzpicture}
    \end{subfigure}
    \vspace{-0.3cm}
    \caption{Logarithmically spaced binning for one aggregated vector with $\mathrm{SI}=0.174$ ($B=50$). Top: empirical bin probabilities $\hat p_l$ (bars, with width equal to the bin width $\Delta i_l$) and bin probabilities $p_l(\boldsymbol\theta^\star_\text{KL})$ of the LN, GG, and LNR distributions, with parameters estimated by minimizing the KL divergence, evaluated at the bin centers $i_l$. Bottom: bin widths $\Delta i_l$ as a function of the bin center $i_l$.}
    \label{Fig:Probabilities}
\end{figure}
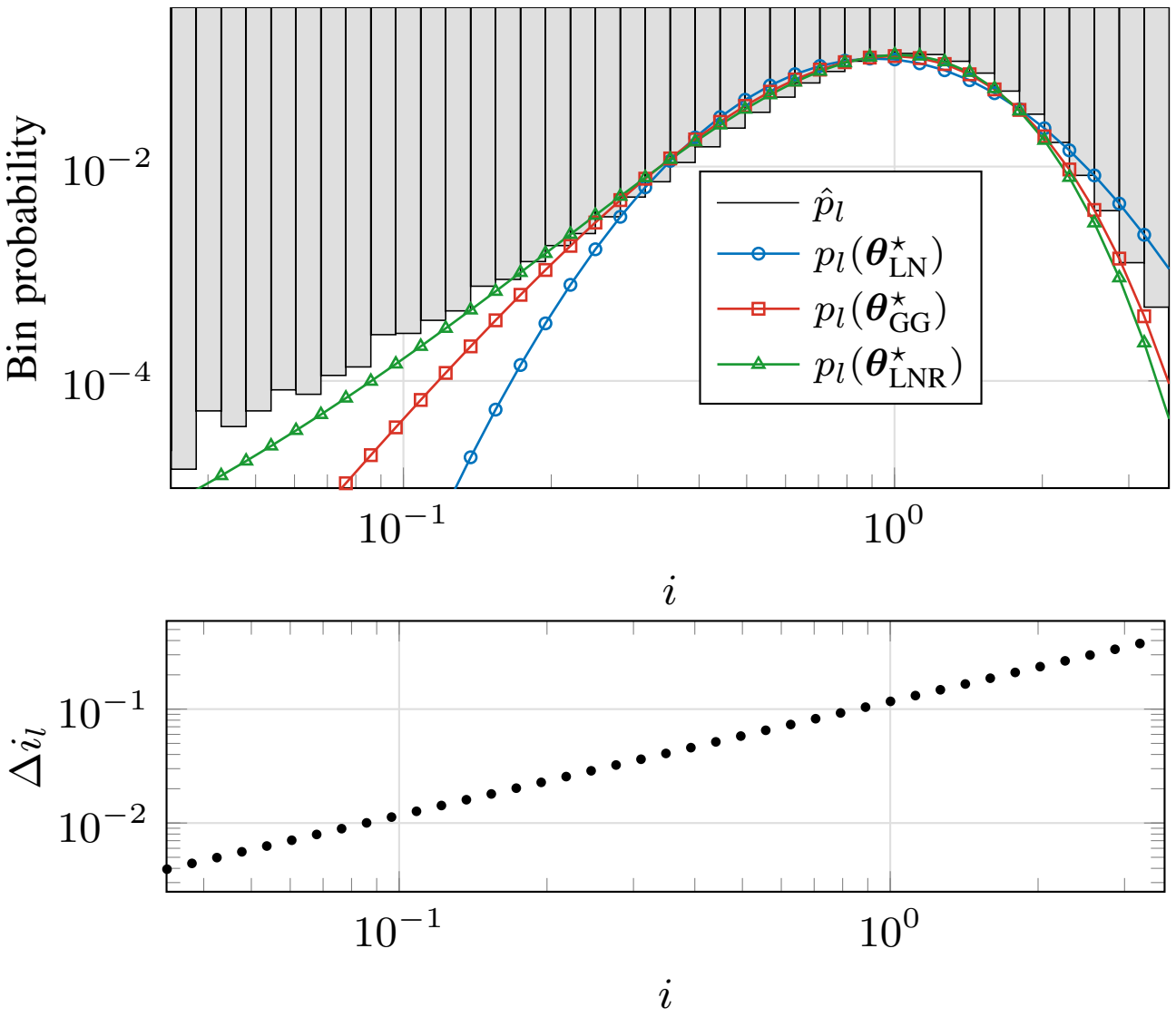
 
Both metrics, KL and MSE, are used (i) as cost functions for parameter estimation and (ii) as goodness-of-fit indicators for comparing the LN, GG, and LNR models with the empirical PDF $\hat{f}_I$. As cost functions, the parameters of each distribution are estimated as
\begin{align}
\boldsymbol\theta^\star_{\mathrm{KL}} &= \underset{\boldsymbol\theta}{\operatorname*{argmin}}\hspace{1mm}   D_{\mathrm{KL}}\left(\hat f_I \,\|\, f_I(\cdot;\boldsymbol\theta)\right), \label{KLexpression}\\
\boldsymbol\theta^\star_{\mathrm{MSE}} &= \underset{\boldsymbol\theta}{\operatorname*{argmin}}  \hspace{1mm} \mathrm{MSE}\left(\hat f_I, f_I(\cdot;\boldsymbol\theta)\right), \label{MSEexpression}
\end{align}
    with $D_{\mathrm{KL}}$ and $\mathrm{MSE}$ given in~\eqref{eq:KLdiv} and~\eqref{eq:MSE}. This procedure is applied independently to each aggregated vector and to each of the LN, GG, and LNR models, yielding a set of estimated parameters per distribution and per criterion.
Fig.~\ref{Fig:Probabilities} illustrates the resulting bin probabilities $\hat p_l$ and $p_l(\boldsymbol\theta^\star_\text{KL})$ for one aggregated vector, together with the corresponding bin widths $\Delta i_l$, which grow with $i$ because of the logarithmic spacing.
 
\subsection{Optimization and Parameter Initialization}
\label{ParametersInitialization}

The minimizations~\eqref{KLexpression} and~\eqref{MSEexpression} are performed numerically with the interior-point algorithm of MATLAB's \texttt{fmincon}, a gradient-based method with finite-difference gradients, under box constraints $0.1\leq\alpha,\beta\leq 500$ for the GG distribution, $10^{-6}\leq\sigma_\text{LN}^2\leq 4900$ for the LN distribution, and $0.01\leq r\leq 1000$ and $10^{-6}\leq\sigma_z^2\leq 2500$ for the LNR distribution. The default stopping criteria are used (optimality tolerance $10^{-6}$, step tolerance $10^{-10}$, and at most 1000 iterations). No ordering constraint between $\alpha$ and $\beta$ is imposed during the optimization. The optimizer requires an initial guess $\boldsymbol\theta_0$ for each distribution and each aggregated vector. In all cases, $\boldsymbol\theta_0$ is computed from the SI of that vector, estimated from all $N$ samples through~\eqref{eq:SI_empirical}.

\paragraph{LN} The LN distribution has a single parameter, $\sigma_\text{LN}^2$. Inverting~\eqref{eq:SI_LN} gives the initial value
\begin{equation}
\sigma_{\text{LN},0}^2 = \ln\left(1+\mathrm{SI}\right),
\end{equation}
which makes the SI of the initial LN exactly equal to the measured one. The optimizer then refines this value, since the SI-matched $\sigma_\text{LN}^2$ is in general not the minimizer of the KL divergence or the MSE.
 
\paragraph{GG} The GG distribution has two parameters, and~\eqref{eq:SI_GG} alone does not determine them. We fix the ratio $\alpha_0=2\beta_0$ and substitute into~\eqref{eq:SI_GG}, which yields
\begin{equation}
\beta_0 = \frac{3+\sqrt{9+8\,\mathrm{SI}}}{4\,\mathrm{SI}}.
\end{equation}
The initialization is deliberately chosen away from the line $\alpha=\beta$. Since the PDF is invariant under the exchange of the values of $\alpha$ and $\beta$, the cost functions are symmetric around this line. At a point on it, the gradient of the cost has no component along the direction $\alpha-\beta$, which can trap gradient-based optimizers there.
 
\paragraph{LNR} For the LNR distribution, as for GG, \eqref{eq:SI_LNR} alone does not determine the two parameters. An arbitrary constraint could be imposed, as for GG: for a fixed $r$, \eqref{eq:SI_LNR} gives $\sigma_z^2=\ln\big((1+\mathrm{SI})(r+1)^2/(r^2+4r+2)\big)$, valid for $\mathrm{SI}>(2r+1)/(r+1)^2$. Instead, we use physically motivated starting pairs $(r_0,\sigma_{z,0}^2)$, taken from the values tabulated in~\cite[Table~1]{LNR_Table} and reproduced in Table~\ref{tab:LNR}.
These values were obtained in~\cite{LNR_Table} by fitting the LNR model to simulated irradiance data in weak turbulence, as a function of the Rytov variance $\sigma_\text{R}^2$ and of the normalized inner scale $l_0/R_\text{F}$ ($l_0$ is the inner scale of the turbulence and $R_\text{F}$ the Fresnel radius). We use the row $l_0/R_\text{F}=0$, since the inner scale of the turbulence was not measured on our link. This choice only affects the starting point, as the parameters are subsequently optimized. Since $\sigma_R^2\approx\mathrm{SI}$ in weak turbulence, we use the measured SI as $\sigma_R^2$ to look up the table, interpolating linearly between the two tabulated values that bound it.
 
\begin{table}[t]
\renewcommand{\arraystretch}{1.3}
\centering
\caption{Initial LNR parameter values for different values of $\text{SI}$ (row $l_0/R_\text{F}=0$ of~\cite[Table~1]{LNR_Table}).}
\label{tab:LNR}
\begin{tabular}{c|ccccc}
\hline
$\text{SI}$ & 0.12 & 0.2 & 0.4 & 0.7 & 1 \\
\hline
$r_0$ & 26.61605 & 15.67765 & 7.45918 & 3.87702 & 2.40635 \\
$\sigma_{z,0}^2$ & 0.04585 & 0.07568 & 0.14697 & 0.24195 & 0.32173 \\
\hline
\end{tabular}
\end{table}
 
The initializations above are computed separately for each aggregated vector, using the SI of that vector, and serve as starting points of the KL- and MSE-based optimizations.
To assess the sensitivity of the estimates to the initial values, we repeated the optimizations with randomly drawn initial values within the parameter bounds and, for the GG distribution, with $\alpha_0=3\beta_0$ instead of $\alpha_0=2\beta_0$. In all of these runs, the final value of the cost function was the same, which suggests, although it does not prove, that the minimum found is global.

\subsection{Sample-Based Validation}
\label{Sec:SamplesBasedValidation}

To validate the logarithmic binning approach, the KL divergence is also computed directly from the independent, normalized samples $\{I_q\}_{q=1}^{N/L}$, without relying on any binning of the empirical PDF. In this sample-based approach, the parameters $\boldsymbol{\theta}$ of each distribution are instead estimated by minimizing the negative log-likelihood (NLL)~\cite[Sec.~2]{White1982},
\begin{equation}
   \mathrm{NLL}(\boldsymbol{\theta})= -\frac{1}{N/L}\sum_{q=1}^{N/L}\ln f_I(i_q;\boldsymbol{\theta}).
   \label{NLLmin}
\end{equation}
The NLL is the Monte Carlo estimate of the cross-entropy between the (unknown) true distribution $f_I$ of $I$ and the fitted model $f_I(\cdot;\boldsymbol{\theta})$, and it is directly related to the KL divergence by,
\begin{multline}
D_\text{KL}\big(f_I \,\|\, f_I(\cdot\,;\boldsymbol\theta)\big)=\int_0^\infty f_I(i)\ln\frac{f_I(i)}{f_I(i;\boldsymbol\theta)}\,\mathrm{d}i\\
=-h(I)-\int_0^\infty f_I(i)\ln f_I(i;\boldsymbol\theta)\,\mathrm{d}i \approx -h(I)+\mathrm{NLL}(\boldsymbol\theta),
\label{eq:NLL_KL}
\end{multline}
which is the KL divergence~\eqref{eq:KL_def}. Its binned estimate~\eqref{eq:KLdiv} converges to it as $B\to\infty$, and the approximation in~\eqref{eq:NLL_KL} becomes exact as $N/L\to\infty$.
Here, $h(I)=-\int f_I(i)\ln f_I (i)\, di$ is the differential entropy of $I$, and the integral $\int f_I (i) \ln f_I(i;\boldsymbol{\theta})\, di$ is approximated by its Monte Carlo estimate $-\mathrm{NLL}(\boldsymbol\theta)$. Since $h(I)$ does not depend on $\boldsymbol{\theta}$, minimizing the NLL is equivalent to minimizing the KL divergence:
\begin{equation}
\boldsymbol\theta^\star_{\mathrm{NLL}} = \underset{\boldsymbol\theta}{\operatorname*{argmin}}\hspace{1mm}   \mathrm{NLL} (\boldsymbol\theta).
\label{NLLmin_theta}
\end{equation}

The differential entropy $h(I)$ is therefore needed only afterward, to convert the NLL into an estimate of the absolute KL divergence for comparison with the binning-based approach. To avoid relying on binning or histogram-based density estimates, $h(I)$ is approximated directly from the samples $\{I_q\}$ using the nonparametric $k$-nearest-neighbour estimator of Kozachenko--Leonenko~\cite{EntropyApprox},
\begin{equation}
    \hat{h}(I)
    =
    \psi(N/L)-\psi(k)+\ln(2)
    +\frac{1}{N/L}\sum_{q=1}^{N/L}\ln \epsilon_q,
\end{equation}
where $\psi(\cdot)$ denotes the digamma function, $\epsilon_q=|I_q-I_{q}^{(k)}|$ is the distance between $I_q$ and its $k$th nearest neighbour $I_{q}^{(k)}$, i.e., the sample, among the other $N/L-1$ samples, with the $k$th smallest distance to $I_q$, and the term $\ln(2)$ is the logarithm of the volume of the one-dimensional unit ball. The value $k=20$ was chosen based on a sensitivity analysis over a range of neighbourhood sizes.

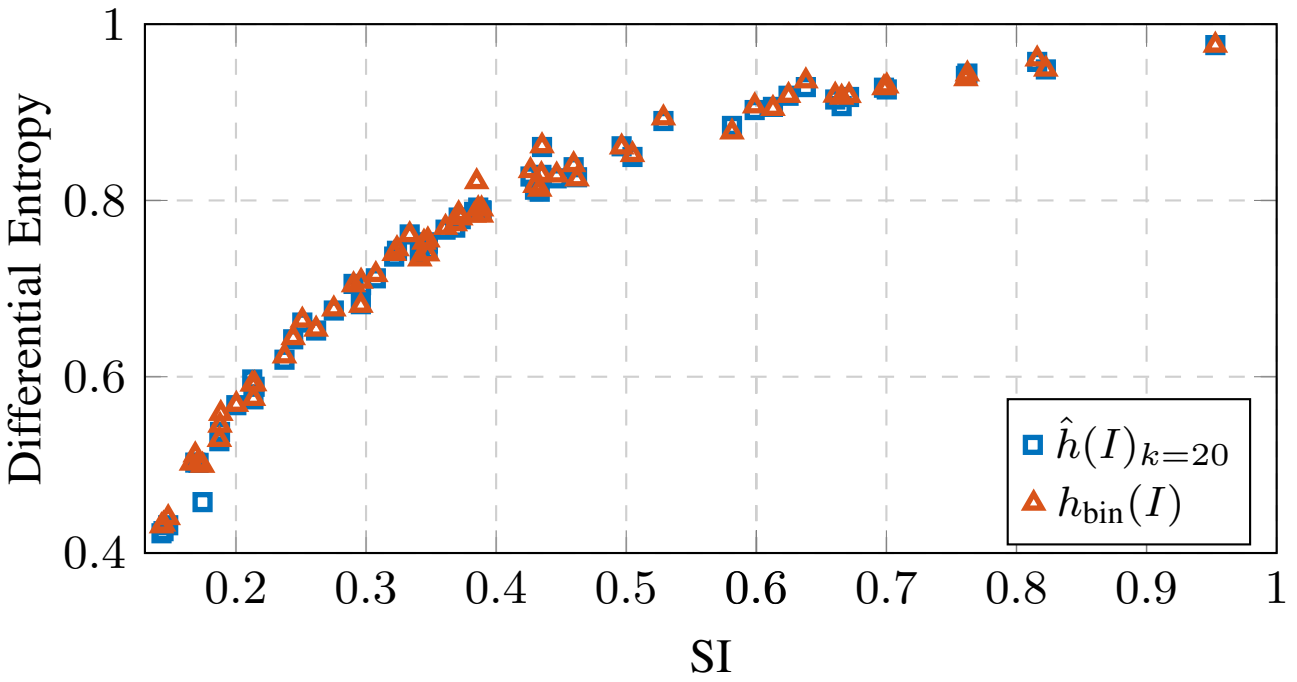
\begin{figure}[t]
    \centering 
\pgfplotsset{compat=1.17}
\usetikzlibrary{arrows,decorations.markings}
\usetikzlibrary{calc,arrows}

\begin{tikzpicture}[scale=1]    


\begin{axis}[ 
    width=0.5\textwidth,
        height=2in,   
         label style={font=\small},
    tick label style={font=\small},
        ylabel={Differential Entropy},
        ymin=0.4,ymax=1,
        xmin=0.13, xmax=1,
        ylabel shift=-1ex,
     xlabel={SI},
    xtick={0.2,0.3,0.4,0.5, 0.6,0.6,0.7,0.8,0.9,1},
    grid=major,
    grid style={dashed,lightgray!75},
      name=bottomaxis
]
  


   


          \addplot [only marks,
    color=color_LN,
    mark=square,
    mark options={solid, scale=0.7,line width=1pt}] file {./txtData/Entropy/Approx/K20.txt}; \label{k20}




    \addplot [only marks,
    color=color_GG,
    mark=triangle,
    mark options={solid, scale=0.9,line width=1pt}] file {./txtData/Entropy/Binning50_logspace.txt};\label{Bin80}

\end{axis}

\node [draw,fill=white,anchor= south west,font=\footnotesize] at (5.7,0.05) {\shortstack[l]{ 
\ref{k20} $\hat h(I)_{k=20}$\\
\ref{Bin80} $h_\text{bin}(I)$}};

\end{tikzpicture}   
     \vspace{-0.55cm}
    \caption{Differential entropy $h(I)$ of the empirical irradiance fluctuations as a function of $\mathrm{SI}$, estimated with the Kozachenko--Leonenko $k$-nearest-neighbour estimator ($k=20$) and from the binned empirical PDF ($B=50$ logarithmically spaced bins).}
    \label{Fig:Entropy_comparison}
\end{figure}

To verify that the binning does not bias the entropy, Fig.~\ref{Fig:Entropy_comparison} compares $\hat{h}(I)$ with the differential entropy computed from the binned empirical PDF,
\begin{equation}
h_\text{bin}(I)=-\sum_{l=1}^{B}\hat p_l\ln\hat f_I(i_l).
\end{equation}
Both estimates are in close agreement over the considered range of $\mathrm{SI}$, which indicates that the binning-based PDF introduces no significant bias in the entropy.

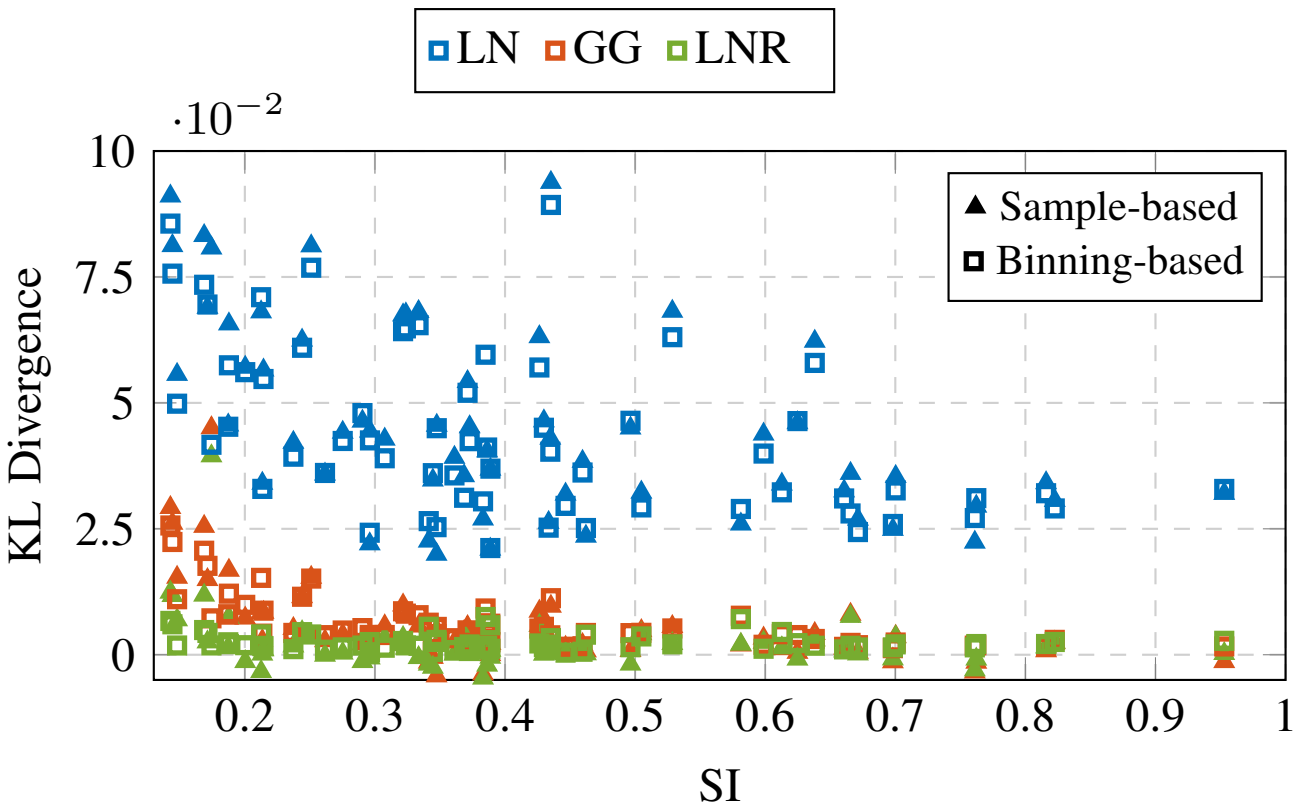
\begin{figure}[t]
    \centering
     \pgfplotslegendfromname{GlobalLegendMSEmin}
        \pgfplotsset{compat=1.17}
\usetikzlibrary{arrows,decorations.markings}
\usetikzlibrary{calc,arrows}

\begin{tikzpicture}[scale=1]    


\begin{axis}[ 
    width=0.5\textwidth,
    height=2in,   
     label style={font=\small},
    tick label style={font=\small},
     xmin=0.13, xmax=1,
    ymin=-0.005, ymax=0.1,  
    ylabel shift=-0.5ex,
     ylabel={KL Divergence},
     xlabel={SI},
    xtick={0.2,0.3,0.4,0.5,0.6,0.7,0.8,0.9,1},
     ytick={0,0.025,0.05,0.075,0.1},
    yticklabels={0,2.5,5,7.5,10},
       scaled y ticks=base 10:-2,
       ytick scale label code/.code={$\cdot10^{-#1}$},
    xticklabels={0.2,0.3,0.4,0.5,0.6,0.7,0.8,0.9,1}, 
    grid=major,
    grid style={dashed,lightgray!75},
      name=bottomaxis
]

\addplot [color=color_LN!100!white,only marks,
    mark=triangle*,mark options={solid, scale=1}] file {./txtData/SamplesApproach_NLLmin/KLvsSI/LN_k20.txt}; \label{LN_k20}

\addplot [only marks,color=color_GG!100!white,
    mark=triangle*,mark options={solid, scale=1}] 
file {./txtData/SamplesApproach_NLLmin/KLvsSI/GG_k20.txt};

\addplot [ only marks,color=color_LR!100!white,mark=triangle*,
    mark options={solid, scale=1}] file {./txtData/SamplesApproach_NLLmin/KLvsSI/LR_k20.txt};




\addplot [color=color_LN!100!white,
    only marks,
    mark=square,
    mark options={solid, scale=0.7,line width=1pt}] 
file {./txtData/Logspace/MatchingExpression_50bins_KLmin/KL_twoTerms/LN.txt}; 

\addplot [color=color_GG!100!white,
    only marks,
    mark=square,
    mark options={solid, scale=0.7,line width=1pt}] 
file {./txtData/Logspace/MatchingExpression_50bins_KLmin/KL_twoTerms/GG.txt};

\addplot [color=color_LR!100!white,
    only marks,
    mark=square,
    mark options={solid, scale=0.7,line width=1pt}] 
file {./txtData/Logspace/MatchingExpression_50bins_KLmin/KL_twoTerms/LR.txt}; 







\addplot[
 color=black,only marks,
    mark=triangle*,mark options={solid, scale=1}
] coordinates {(0,0) (2,2)}; \label{SamplesApproach}
\addplot[
 color=black,
    only marks,
    mark=square,
    mark options={solid, scale=0.7,line width=1pt}
] coordinates {(0,0) (2,2)}; \label{BinningApproach}

\end{axis} 

\node [draw,fill=white,anchor= south west,font=\footnotesize] at (5.25,2.5) {\shortstack[l]{
    \ref{SamplesApproach} Sample-based\\
    \ref{BinningApproach}   Binning-based
}};

\end{tikzpicture}   
          \vspace{-0.1cm}
    \caption{Validation of the logarithmically spaced binning approach through comparison with the sample-based approach. KL divergence obtained with both approaches for LN, GG, and LNR distributions as a function of the SI. }
    \label{Fig:Validation}
\end{figure}

\begin{figure*}[t!]
    \centering
    
    \pgfplotslegendfromname{GlobalLegendMSEmin}
    
    \begin{subfigure}[t]{0.48\textwidth}
        \centering       
        \pgfplotsset{compat=1.17}
\usetikzlibrary{arrows,decorations.markings}
\usetikzlibrary{calc,arrows}

\begin{tikzpicture}[scale=1]    


\begin{axis}[ 
    width=1\textwidth,
    height=1.6in,   
    label style={font=\small},
    tick label style={font=\small},
     xmin=0.13, xmax=1,
    ymin=-0.002, ymax=0.1,  
    ylabel shift=-0.5ex,
     ylabel={KL Divergence},
     xlabel={SI},
    xtick={0.2,0.3,0.4,0.5,0.6,0.7,0.8,0.9,1},
     ytick={0,0.025,0.05,0.075,0.1},
       yticklabels={0,2.5,5,7.5,10},
       scaled y ticks=base 10:-2,
       ytick scale label code/.code={$\cdot10^{-#1}$},
    xticklabels={0.2,0.3,0.4,0.5,0.6,0.7,0.8,0.9,1}, 
    grid=major,
    grid style={dashed,lightgray!75},
      name=bottomaxis
]







\addplot [color=color_LN,
    only marks,
    mark=square,
    mark options={solid, scale=0.7,line width=1pt}] 
file {./txtData/Logspace/MatchingExpression_50bins_KLmin/KL/LN.txt}; 

\addplot [color=color_GG,
    only marks,
    mark=square,
    mark options={solid, scale=0.7,line width=1pt}] 
file {./txtData/Logspace/MatchingExpression_50bins_KLmin/KL/GG.txt}; 

\addplot [color=color_LR,
    only marks,
    mark=square,
    mark options={solid, scale=0.7,line width=1pt}] 
file {./txtData/Logspace/MatchingExpression_50bins_KLmin/KL/LR.txt};

\end{axis}

\end{tikzpicture}
        \vspace{-1ex}
        \pgfplotsset{compat=1.17}
\usetikzlibrary{arrows,decorations.markings}
\usetikzlibrary{calc,arrows}

\begin{tikzpicture}[scale=1]    


\begin{axis}[ 
    width=1\textwidth,
    height=1.6in,   
     label style={font=\small},
    tick label style={font=\small},
     xmin=0.13, xmax=1,
    ymin=-0.001, ymax=0.03,  
    ylabel shift=0.5ex,
     ylabel={MSE},
     xlabel={SI},
    xtick={0.2,0.3,0.4,0.5,0.6,0.7,0.8,0.9,1},
     ytick={0,0.01,0.02,0.03},
    xticklabels={0.2,0.3,0.4,0.5,0.6,0.7,0.8,0.9,1}, 
    grid=major,
    grid style={dashed,lightgray!75},
      name=bottomaxis
]
  






\addplot [color=color_LN,
    only marks,
    mark=square,
    mark options={solid, scale=0.7,line width=1pt}] 
file {./txtData/Logspace/MatchingExpression_50bins_KLmin/MSE/LN.txt}; 

\addplot [color=color_GG,
    only marks,
    mark=square,
    mark options={solid, scale=0.7,line width=1pt}] 
file {./txtData/Logspace/MatchingExpression_50bins_KLmin/MSE/GG.txt}; 

\addplot [color=color_LR,
    only marks,
    mark=square,
    mark options={solid, scale=0.7,line width=1pt}] 
file {./txtData/Logspace/MatchingExpression_50bins_KLmin/MSE/LR.txt}; 




\end{axis}

\end{tikzpicture}   
        \vspace{-0.5ex}
        \caption{Parameters estimated by minimizing the KL divergence.}
        \label{FigKLmin_KLandMSE}
    \end{subfigure}
    \hfill
    \begin{subfigure}[t]{0.48\textwidth}
        \centering  
        \pgfplotsset{compat=1.17}
\usetikzlibrary{arrows,decorations.markings}
\usetikzlibrary{calc,arrows}

\begin{tikzpicture}[scale=1]    


\begin{axis}[ 
    width=1\textwidth,
    height=1.6in,   
     label style={font=\small},
    tick label style={font=\small},
     xmin=0.13, xmax=1,
    ymin=-0.002, ymax=0.11,  
    ylabel shift=0.5ex,
     ylabel={KL Divergence},
     xlabel={SI},
    xtick={0.2,0.3,0.4,0.5,0.6,0.7,0.8,0.9,1},
     ytick={0,0.025,0.05,0.075,0.1},
      yticklabels={0,2.5,5,7.5,10},
       scaled y ticks=base 10:-2,
       ytick scale label code/.code={$\cdot10^{-#1}$},
    xticklabels={0.2,0.3,0.4,0.5,0.6,0.7,0.8,0.9,1}, 
    grid=major,
    grid style={dashed,lightgray!75},
      name=bottomaxis
]




\addplot [color=color_LN,
    only marks,
    mark=square,
    mark options={solid, scale=0.7,line width=1pt}] 
file {./txtData/Logspace/MatchingExpression_50bins_MSEmin/KL/LN.txt}; 

\addplot [color=color_GG,
    only marks,
    mark=square,
    mark options={solid, scale=0.7,line width=1pt}] 
file {./txtData/Logspace/MatchingExpression_50bins_MSEmin/KL/GG.txt}; 

\addplot [color=color_LR,
    only marks,
    mark=square,
    mark options={solid, scale=0.7,line width=1pt}] 
file {./txtData/Logspace/MatchingExpression_50bins_MSEmin/KL/LR.txt}; 

\end{axis}

\end{tikzpicture}   
        \vspace{-1ex}   
        \pgfplotsset{compat=1.17}
\usetikzlibrary{arrows,decorations.markings}
\usetikzlibrary{calc,arrows}

\begin{tikzpicture}[scale=1]    


\begin{axis}[ 
    width=1\textwidth,
    height=1.6in,   
     label style={font=\small},
    tick label style={font=\small},
     xmin=0.13, xmax=1,
    ymin=-0.0005, ymax=0.035,  
    ylabel shift=0.5ex,
     ylabel={MSE},
     xlabel={SI},
    xtick={0.2,0.3,0.4,0.5,0.6,0.7,0.8,0.9,1},
     ytick={0,0.01,0.02, 0.03},
    xticklabels={0.2,0.3,0.4,0.5,0.6,0.7,0.8,0.9,1}, 
     legend style = {at={(0.0,0.04)}, anchor=south,   font=\small, legend columns=3},
        legend entries={LN \hspace{2ex}, GG \hspace{2ex}, LNR \hspace{2ex}},
        legend to name={GlobalLegendMSEmin}, 
    grid=major,
    grid style={dashed,lightgray!75},
      name=bottomaxis
]







\addplot [color=color_LN!100!white,
    only marks,
    mark=square,
    mark options={solid, scale=0.7,line width=1pt}] 
file {./txtData/Logspace/MatchingExpression_50bins_MSEmin/MSE/LN.txt}; 

\addplot [color=color_GG!100!white,
    only marks, mark=square,
    mark options={solid, scale=0.7,line width=1pt}] 
file {./txtData/Logspace/MatchingExpression_50bins_MSEmin/MSE/GG.txt};

\addplot [color=color_LR!100!white,
    only marks, mark=square,
    mark options={solid, scale=0.7,line width=1pt}] 
file {./txtData/Logspace/MatchingExpression_50bins_MSEmin/MSE/LR.txt}; 

\end{axis}

\end{tikzpicture}   
         \vspace{-0.5ex}
        \caption{Parameters estimated by minimizing the MSE.}
        \label{FigMSEmin_KLandMSE}
    \end{subfigure}
    
    \caption{KL divergence (top row) and MSE (bottom row) as a function of SI for the LN, GG, and LNR distributions. The left column shows the results obtained with distribution parameters estimated by minimizing the KL divergence via \eqref{KLexpression}, whereas the right column shows the results obtained with parameters estimated by minimizing the MSE~\eqref{MSEexpression}.}
    \label{FigKLvsMSEcomparison}
\end{figure*}
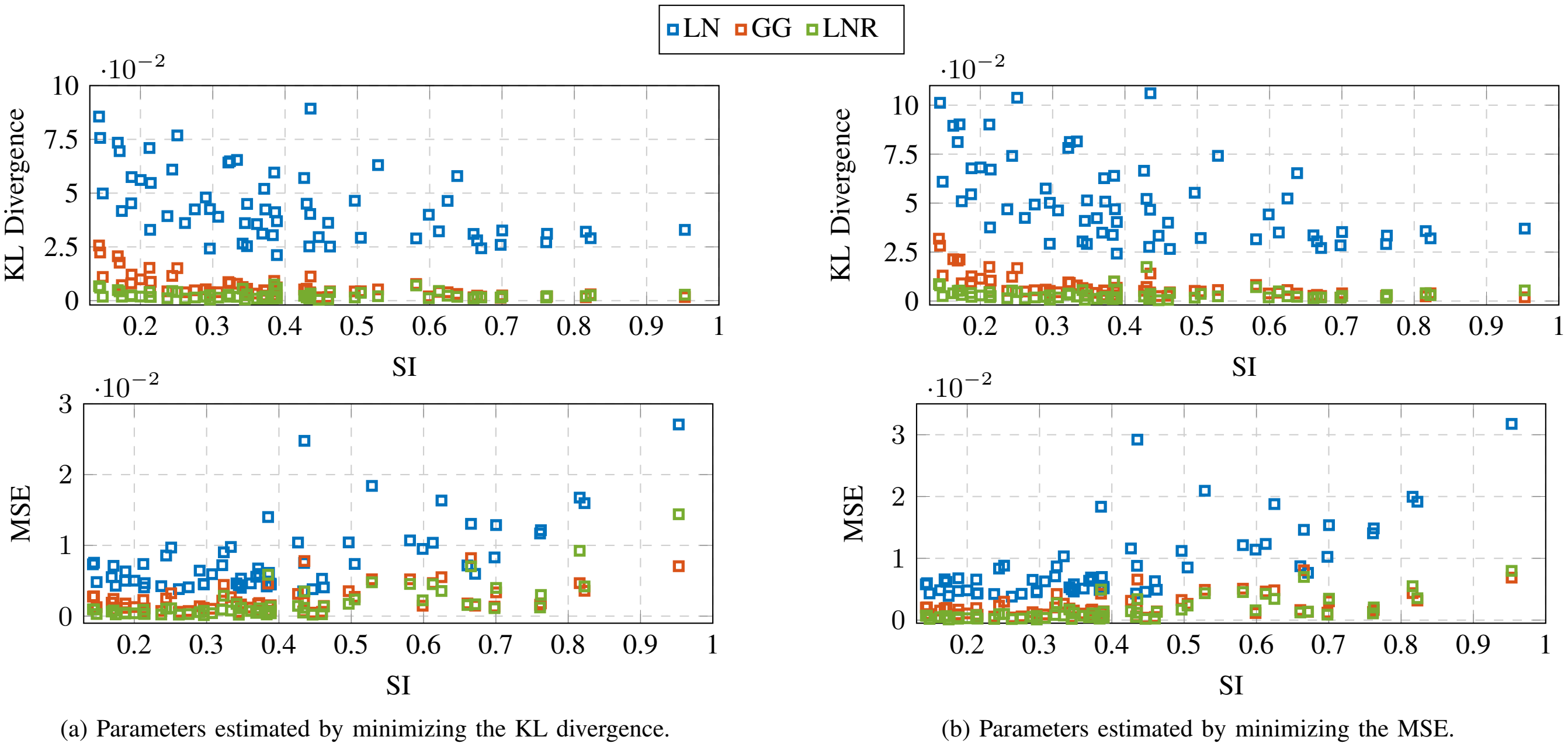

For each fitted distribution, the KL divergence of the sample-based approach is then estimated as
\begin{equation}
\hat{D}_{\mathrm{KL}}\left(f_I \,\|\, f_I(\cdot\,;\boldsymbol\theta^\star_{\mathrm{NLL}})\right) = \mathrm{NLL}(\boldsymbol\theta^\star_{\mathrm{NLL}}) - \hat{h}(I).
\end{equation}
Fig.~\ref{Fig:Validation} compares the KL divergence obtained with the binning-based approach, using $\boldsymbol\theta^\star_\text{KL}$ from~\eqref{KLexpression} (squares), and with the sample-based approach, using $\boldsymbol\theta^\star_\text{NLL}$ from~\eqref{NLLmin_theta} (triangles), as a function of SI, for the three fitted distributions, following the color convention used throughout this work: blue for LN, red for GG, and green for LNR. The close agreement observed between the two approaches across the considered range of SI confirms that the logarithmic binning approach with $B=50$ provides an accurate estimate of the KL divergence. Based on this validation, the remainder of this work relies on the binning-based approach.\footnote{An analogous sample-based validation is not possible for the MSE: unlike the KL divergence, which can be written as an expectation and estimated by a sample average, the MSE compares the densities themselves and therefore always requires a density estimate.}

\vspace{-1ex}
\section{Experimental Results}
\label{Sec:Results}

This section presents the experimental results obtained by applying the methodology described in Sec.~\ref{Sec:ParamEstimation} to the 30-hour measurement campaign introduced in Sec.~\ref{Sec:DataPreprocessing}. The analysis focuses on aggregated vectors falling within the  weak turbulence regime with $0.13 < \text{SI} \leq 1$, which was also explored in our previous work~\cite{OFC2026}. Here, we extend that initial investigation through a more comprehensive analysis of the experimental data, providing a detailed assessment of the accuracy of the LN, GG, and LNR distributions, introduced in Sec.~\ref{Sec:Distributions}, across this turbulence regime.

The results are organized as follows. First, the goodness-of-fit of the three distributions is evaluated using the KL divergence and the MSE metrics defined in Sec.~\ref{Sec:Preliminaries} and estimated as described in Sec.~\ref{Sec:ParamEstimation}, comparing the estimates obtained by minimizing each metric across the considered range of SI values.
Second, a visual comparison of the fitted and empirical PDFs is presented for representative scenarios, illustrating how the KL- and MSE-based estimation criteria translate into differences in the shape of the fitted curves.
Third, the accuracy of each distribution is further assessed by comparing higher-order statistical moments, namely the SI, skewness, and kurtosis, computed both from the fitted models and from the empirical data. Together, these results provide converging evidence on which statistical model best captures the irradiance fluctuations observed over the deployed FSO link.
In all figures of this section, blue, red, and green denote the LN, GG, and LNR distributions, respectively, as in Sec.~\ref{Sec:SamplesBasedValidation}, and black denotes results obtained from the data.

\subsection{Goodness-of-fit Results}

Fig.~\ref{FigKLvsMSEcomparison} shows the KL divergence (top row) and MSE (bottom row) as a function of SI from~\eqref{eq:SI_empirical} for the different distributions. The left column presents the results obtained when the distribution parameters are estimated by minimizing the KL divergence via~\eqref{KLexpression}, and the right column those obtained by minimizing the MSE via~\eqref{MSEexpression}. This allows the influence of the parameter-estimation criterion on the resulting goodness-of-fit metrics to be assessed. 

Across all four panels, the LNR distribution achieves the lowest values of both metrics virtually over the complete SI range, regardless of the estimation criterion. As shown in Table~\ref{tab:reduction}, LNR reduces the KL divergence and MSE, averaged over all aggregated vectors, with respect to both LN and GG, regardless of the estimation criterion. The reductions are largest relative to LN (78.7--93.6\%) and smaller, but still substantial, relative to GG (33.0--48.4\%).


\begin{table}[t]
\renewcommand{\arraystretch}{1.3}
\centering
\caption{Reduction of the mean KL divergence and MSE, averaged over all aggregated vectors, achieved by LNR relative to LN and GG, for each estimation criterion.}
\label{tab:reduction}
\begin{tabular}{cc|cc}
\hline
\multirow{2}{*}{Metric} & \multirow{2}{*}{Estimation criterion} & \multicolumn{2}{c}{LNR reduction relative to} \\
 & & LN & GG \\
\hline
\multirow{2}{*}{KL divergence} & KL minimization  & 93.6\% & 48.4\% \\
                               & MSE minimization & 92.9\% & 45.2\% \\
\hline
\multirow{2}{*}{MSE}           & MSE minimization & 82.6\% & 36.3\% \\
                               & KL minimization  & 78.7\% & 33.0\% \\
\hline
\end{tabular}
\end{table}

In both cases, the larger reduction occurs when the evaluation metric matches the estimation criterion. Optimizing a distribution directly for a given metric lowers its value under that metric for all models, but the benefit is larger for LNR, whose shape can follow the empirical PDF more closely, than for LN and GG, whose mismatch is partly structural. The differences between criteria are, however, small (at most 4 percentage points), so the advantage of LNR does not depend on the choice of estimation criterion.

GG generally follows LNR closely: its metric values are higher, but the differences are small compared with those of LN, indicating a comparable goodness-of-fit. The advantage of LNR over GG in terms of KL divergence is most pronounced for $\mathrm{SI}<0.3$, whereas GG slightly outperforms LNR for the few vectors with $\mathrm{SI}>0.8$ in all four panels. In contrast, LN consistently yields the largest errors: its MSE grows progressively with SI, while its KL divergence remains large over the entire range. We verified that this ranking is preserved when the MSE is computed without the logarithmic weighting, i.e., with $w=1$ in Sec.~\ref{Sec:Preliminaries}.

These results agree with those obtained over a 1.5-km horizontal ground path in~\cite{McLaren2012}, where LNR yielded the lowest fitting error, but differ from those obtained over a 12-km slant path in the same work, where LN fitted slightly better than LNR for $\text{SI}\gtrsim 0.3$. Our link, being horizontal and near the ground, is closer to the former, whereas the slant path runs mostly far from the ground and was measured with much larger apertures (120--150~mm).

\subsection{Visual PDF Comparison}
\label{Sec:resultsPDFs}

\begin{figure*}[!t]
\centering

\pgfplotslegendfromname{GlobalLegendPDF}

\begin{subfigure}[t]{0.32\linewidth}
    \centering

    \usetikzlibrary{arrows,decorations.markings}
    \usetikzlibrary{calc,arrows}    
    

    \pgfplotsset{set layers} 
    
    \begin{tikzpicture}[scale=1]    
    
\begin{semilogyaxis}[
    width=1.1\textwidth,
    height=2.1in,
    label style={font=\small},
    xmode=log,
    ymode=log,
    xmin=2e-2, xmax=3.5,
    ymin=2.5e-3, ymax=1.1,
    xlabel={$i$},
    ylabel shift=-1.5ex,
    xlabel shift=-0.5ex,
    ylabel={PDF},
    ytick={0.0001,0.001,0.01,0.1,1},
    yticklabels={$10^{-4}$,$10^{-3}$,$10^{-2}$,$10^{-1}$,$10^{0}$},
     tick label style={font=\small},
    yticklabel style={xshift=-2pt},
    xticklabel style={yshift=-2pt},
    grid=major,
    z buffer=sort
    ]
\addplot [ only marks,
    color=black,
    mark=*,
    mark layer=area,
    mark options={solid, scale=0.7},on layer=axis background] 
file {./txtData/Logspace/MatchingExpression_50bins_KLmin/PDFs/SI0174/Emp.txt};

\addplot [color=color_LN,dashed,line width=1.2pt,mark options={solid},on layer=axis foreground] 
file {./txtData/Logspace/MatchingExpression_50bins_KLmin/PDFs/SI0174/LN.txt};

\addplot [color=color_GG,dashed,line width=1.2pt,mark options={solid},on layer=axis foreground] 
file {./txtData/Logspace/MatchingExpression_50bins_KLmin/PDFs/SI0174/GG.txt};

\addplot [color=color_LR,dashed,line width=1.2pt,mark options={solid},on layer=axis foreground] 
file {./txtData/Logspace/MatchingExpression_50bins_KLmin/PDFs/SI0174/LR.txt};

    \end{semilogyaxis}


    \node [coordinate](input) {};

    \end{tikzpicture}
\end{subfigure}
\hfill
\begin{subfigure}[t]{0.32\linewidth}
    \centering

    \usetikzlibrary{arrows,decorations.markings}
    \usetikzlibrary{calc,arrows}    
    
    \definecolor{my_pink}{rgb}{1,0.07,0.65}
\definecolor{my_g}{rgb}{0.09,0.71,0.14}
\definecolor{FEC}{rgb}{0.5, 0.0, 0.13}

    \pgfplotsset{set layers} 
    
    \begin{tikzpicture}[scale=1]    
    
   \begin{semilogyaxis}[ 
      width=1.1\textwidth,
    height=2.1in,
    label style={font=\small},
    xmode=log,
    ymode=log,
    xmin=3e-3, xmax=4,
    ymin=1e-2, ymax=1.1,
    xlabel={$i$},
    ylabel shift=-1.5ex,
    xlabel shift=-0.5ex,
    ytick={0.0001,0.001,0.01,0.1,1},
    yticklabel style={xshift=-2pt},
    xticklabel style={yshift=-2pt},
    grid=major
    ]
\addplot [ only marks,
    color=black,
    mark=*,
    mark layer=area,
    mark options={solid, scale=0.7},on layer=axis background] 
file {./txtData/Logspace/MatchingExpression_50bins_KLmin/PDFs/SI0447/Emp.txt};

\addplot [color=color_LN,dashed,line width=1.2pt,mark options={solid},on layer=axis foreground] 
file {./txtData/Logspace/MatchingExpression_50bins_KLmin/PDFs/SI0447/LN.txt};

\addplot [color=color_GG,dashed,line width=1.2pt,mark options={solid},on layer=axis foreground] 
file {./txtData/Logspace/MatchingExpression_50bins_KLmin/PDFs/SI0447/GG.txt};

\addplot [color=color_LR,dashed,line width=1.2pt,mark options={solid},on layer=axis foreground] 
file {./txtData/Logspace/MatchingExpression_50bins_KLmin/PDFs/SI0447/LR.txt};

    \end{semilogyaxis}


    \node [coordinate](input) {};

    \end{tikzpicture}
\end{subfigure}
\hfill
\begin{subfigure}[t]{0.32\linewidth}
    \centering

    \usetikzlibrary{arrows,decorations.markings}
    \usetikzlibrary{calc,arrows}    
    
    \definecolor{my_pink}{rgb}{1,0.07,0.65}
\definecolor{my_g}{rgb}{0.09,0.71,0.14}
\definecolor{FEC}{rgb}{0.5, 0.0, 0.13}

    \pgfplotsset{set layers} 
    
    \begin{tikzpicture}[scale=1]    
    
   \begin{semilogyaxis}[ 
       width=1.1\textwidth,
       height=2.1in,   
         label style={font=\small},  
           xmode=log,
          ymode=log,
        xmin=3e-3, xmax=4,
        ymin=1e-2, ymax=1.1,  
        xlabel={$i$}, 
        ylabel shift=-2ex,
        xlabel shift=-0.5ex,  
       ytick={0.001,0.01,0.1,1},
       yticklabel style={xshift=-2pt} ,
        xticklabel style={yshift=-2pt},
             grid=major,
    clip=true,
    set layers,
    z buffer=sort,
    ]
\addplot [ only marks,
    color=black,
    mark=*,
    mark layer=area,
    mark options={solid, scale=0.7},on layer=axis background] 
file {./txtData/Logspace/MatchingExpression_50bins_KLmin/PDFs/SI08159/Emp.txt};

\addplot [color=color_LN,dashed,line width=1.2pt,mark options={solid},on layer=axis foreground] 
file {./txtData/Logspace/MatchingExpression_50bins_KLmin/PDFs/SI08159/LN.txt};

\addplot [color=color_GG,dashed,line width=1.2pt,mark options={solid},on layer=axis foreground] 
file {./txtData/Logspace/MatchingExpression_50bins_KLmin/PDFs/SI08159/GG.txt};

\addplot [color=color_LR,dashed,line width=1.2pt,mark options={solid},on layer=axis foreground] 
file {./txtData/Logspace/MatchingExpression_50bins_KLmin/PDFs/SI08159/LR.txt};

    \end{semilogyaxis}


    \node [coordinate](input) {};

    \end{tikzpicture}
\end{subfigure}
\begin{subfigure}[t]{0.32\linewidth}
    \centering
     \vspace{-5.1cm}
    \hspace{-0.9cm}
    \resizebox{0.52\linewidth}{!}{
            \usetikzlibrary{arrows,decorations.markings}
    \usetikzlibrary{calc,arrows}

    \begin{tikzpicture}[scale=1]    
    
   \begin{axis}[ 
       width=1.05\textwidth,
       height=1.85in,   
          label style={font=\large},
         tick label style={font=\large},
        xmin=0.4, xmax=1.5,
        ymin=0.4, 
        ymax=1.1,  
        yticklabel style={xshift=0pt} ,
        xticklabel style={yshift=-2pt},
        ytick={0.4,0.6,0.8,1},
        xtick={0.4,0.7,1,1.3},
         legend style = {at={(0.0,0.04)}, anchor=south,   font=\small, legend columns=4},
        legend entries={$\hat f_I(i_l)$ \hspace{2ex}, $f_I(i_l;\boldsymbol\theta_\text{LN})$ \hspace{2ex}, $f_I(i_l;\boldsymbol\theta_\text{GG})$ \hspace{2ex}, $f_I(i_l;\boldsymbol\theta_\text{LNR})$ \hspace{2ex}},
        legend to name={GlobalLegendPDF}, 
          grid=major,
          axis background/.style={fill=white}  
    ]

\addplot [ only marks,
    color=black,
    mark=*,
    mark layer=area,
    mark options={solid, scale=0.7},on layer=axis background] 
file {./txtData/Logspace/MatchingExpression_50bins_KLmin/PDFs/SI0174/Emp.txt};

\addplot [color=color_LN,dashed,line width=1.2pt,mark options={solid},on layer=axis foreground] 
file {./txtData/Logspace/MatchingExpression_50bins_KLmin/PDFs/SI0174/LN.txt};

\addplot [color=color_GG,dashed,line width=1.2pt,mark options={solid},on layer=axis foreground] 
file {./txtData/Logspace/MatchingExpression_50bins_KLmin/PDFs/SI0174/GG.txt};

\addplot [color=color_LR,dashed,line width=1.2pt,mark options={solid},on layer=axis foreground] 
file {./txtData/Logspace/MatchingExpression_50bins_KLmin/PDFs/SI0174/LR.txt};
   
    \end{axis}


    \node [coordinate](input) {};

    \end{tikzpicture}
    }
\end{subfigure}
\hfill
\begin{subfigure}[t]{0.32\linewidth}
    \centering
    \vspace{-5.1cm}
    \hspace{-1.25cm} 
    \resizebox{0.52\linewidth}{!}{
            \usetikzlibrary{arrows,decorations.markings}
    \usetikzlibrary{calc,arrows}

    \begin{tikzpicture}[scale=1]    
    
   \begin{axis}[ 
       width=1.05\textwidth,
       height=1.85in,   
       label style={font=\large},
         tick label style={font=\large},
        xmin=0.2, xmax=1.2,
        ymin=0.4, 
        ymax=0.9,  
        yticklabel style={xshift=-0pt} ,
        xticklabel style={yshift=-2pt},
        ytick={0.4,0.6,0.8},
        xtick={0.3,0.6,0.9,1.2},
          grid=major,
          axis background/.style={fill=white}  
    ]

\addplot [ only marks,
    color=black,
    mark=*,
    mark layer=area,
    mark options={solid, scale=0.7},on layer=axis background] 
file {./txtData/Logspace/MatchingExpression_50bins_KLmin/PDFs/SI0447/Emp.txt};

\addplot [color=color_LN,dashed,line width=1.2pt,mark options={solid},on layer=axis foreground] 
file {./txtData/Logspace/MatchingExpression_50bins_KLmin/PDFs/SI0447/LN.txt};

\addplot [color=color_GG,dashed,line width=1.2pt,mark options={solid},on layer=axis foreground] 
file {./txtData/Logspace/MatchingExpression_50bins_KLmin/PDFs/SI0447/GG.txt};

\addplot [color=color_LR,dashed,line width=1.2pt,mark options={solid},on layer=axis foreground] 
file {./txtData/Logspace/MatchingExpression_50bins_KLmin/PDFs/SI0447/LR.txt};
   
    \end{axis}


    \node [coordinate](input) {};

    \end{tikzpicture}
    }
\end{subfigure}
\hfill
\begin{subfigure}[t]{0.32\linewidth}
   \vspace{-3.5cm}
   \hspace{2.35cm} 
    \resizebox{0.52\linewidth}{!}{
            \usetikzlibrary{arrows,decorations.markings}
    \usetikzlibrary{calc,arrows}

    \begin{tikzpicture}[scale=1]    
    
   \begin{axis}[ 
       width=1.05\textwidth,
       height=1.85in,   
         label style={font=\large},
         tick label style={font=\large},
        xmin=0.1, xmax=1,
        ymin=0.4, 
        ymax=1,  
        yticklabel style={xshift=-2pt} ,
        xticklabel style={yshift=-2pt},
        ytick={0.4,0.6,0.8,1},
        xtick={0.1,0.4,0.7,1},
          grid=major,
          axis background/.style={fill=white}  
    ]

\addplot [ only marks,
    color=black,
    mark=*,
    mark layer=area,
    mark options={solid, scale=0.7},on layer=axis background] 
file {./txtData/Logspace/MatchingExpression_50bins_KLmin/PDFs/SI08159/Emp.txt};

\addplot [color=color_LN,dashed,line width=1.2pt,mark options={solid},on layer=axis foreground] 
file {./txtData/Logspace/MatchingExpression_50bins_KLmin/PDFs/SI08159/LN.txt};

\addplot [color=color_GG,dashed,line width=1.2pt,mark options={solid},on layer=axis foreground] 
file {./txtData/Logspace/MatchingExpression_50bins_KLmin/PDFs/SI08159/GG.txt};

\addplot [color=color_LR,dashed,line width=1.2pt,mark options={solid},on layer=axis foreground] 
file {./txtData/Logspace/MatchingExpression_50bins_KLmin/PDFs/SI08159/LR.txt};
   
    \end{axis}


    \node [coordinate](input) {};

    \end{tikzpicture}
    }
\end{subfigure}
\vspace{0cm}
\begin{subfigure}[t]{0.32\linewidth}
    \centering

    \usetikzlibrary{arrows,decorations.markings}
    \usetikzlibrary{calc,arrows}    
    

    \pgfplotsset{set layers} 
    
    \begin{tikzpicture}[scale=1]    
    
\begin{semilogyaxis}[
    width=1.1\textwidth,
    height=2.1in,
    label style={font=\small},
    xmode=log,
    ymode=log,
    xmin=2e-2, xmax=4,
    ymin=2.5e-3, ymax=1.1,
    xlabel={$i$},
    ylabel shift=-1.5ex,
    xlabel shift=-0.5ex,
    ylabel={PDF},
    ytick={0.0001,0.001,0.01,0.1,1},
    yticklabels={$10^{-4}$,$10^{-3}$,$10^{-2}$,$10^{-1}$,$10^{0}$},
     tick label style={font=\small},
    yticklabel style={xshift=-2pt},
    xticklabel style={yshift=-2pt},
    grid=major,
    z buffer=sort
    ]
\addplot [ only marks,
    color=black,
    mark=*,
    mark layer=area,
    mark options={solid, scale=0.7},on layer=axis background] 
file {./txtData/Logspace/MatchingExpression_50bins_MSEmin/PDFs/SI0174/Emp.txt};

\addplot [color=color_LN,dashed,line width=1.2pt,mark options={solid},on layer=axis foreground] 
file {./txtData/Logspace/MatchingExpression_50bins_MSEmin/PDFs/SI0174/LN.txt};

\addplot [color=color_GG,dashed,line width=1.2pt,mark options={solid},on layer=axis foreground] 
file {./txtData/Logspace/MatchingExpression_50bins_MSEmin/PDFs/SI0174/GG.txt};

\addplot [color=color_LR,dashed,line width=1.2pt,mark options={solid},on layer=axis foreground] 
file {./txtData/Logspace/MatchingExpression_50bins_MSEmin/PDFs/SI0174/LR.txt};

    \end{semilogyaxis}


    \node [coordinate](input) {};

    \end{tikzpicture}
\end{subfigure}
\hfill
\begin{subfigure}[t]{0.32\linewidth}
    \centering

    \usetikzlibrary{arrows,decorations.markings}
    \usetikzlibrary{calc,arrows}    
    
    \definecolor{my_pink}{rgb}{1,0.07,0.65}
\definecolor{my_g}{rgb}{0.09,0.71,0.14}
\definecolor{FEC}{rgb}{0.5, 0.0, 0.13}

    \pgfplotsset{set layers} 
    
    \begin{tikzpicture}[scale=1]    
    
   \begin{semilogyaxis}[ 
      width=1.1\textwidth,
    height=2.1in,
    label style={font=\small},
    xmode=log,
    ymode=log,
    xmin=3e-3, xmax=4,
    ymin=1e-2, ymax=1.1,
    xlabel={$i$},
    ylabel shift=-1.5ex,
    xlabel shift=-0.5ex,
    ytick={0.0001,0.001,0.01,0.1,1},
    yticklabel style={xshift=-2pt},
    xticklabel style={yshift=-2pt},
    grid=major
    ]
\addplot [ only marks,
    color=black,
    mark=*,
    mark layer=area,
    mark options={solid, scale=0.7},on layer=axis background] 
file {./txtData/Logspace/MatchingExpression_50bins_MSEmin/PDFs/SI0447/Emp.txt};

\addplot [color=color_LN,dashed,line width=1.2pt,mark options={solid},on layer=axis foreground] 
file {./txtData/Logspace/MatchingExpression_50bins_MSEmin/PDFs/SI0447/LN.txt};

\addplot [color=color_GG,dashed,line width=1.2pt,mark options={solid},on layer=axis foreground] 
file {./txtData/Logspace/MatchingExpression_50bins_MSEmin/PDFs/SI0447/GG.txt};

\addplot [color=color_LR,dashed,line width=1.2pt,mark options={solid},on layer=axis foreground] 
file {./txtData/Logspace/MatchingExpression_50bins_MSEmin/PDFs/SI0447/LR.txt};

    \end{semilogyaxis}


    \node [coordinate](input) {};

    \end{tikzpicture}
\end{subfigure}
\hfill
\begin{subfigure}[t]{0.32\linewidth}
    \centering

    \usetikzlibrary{arrows,decorations.markings}
    \usetikzlibrary{calc,arrows}    
    
    \definecolor{my_pink}{rgb}{1,0.07,0.65}
\definecolor{my_g}{rgb}{0.09,0.71,0.14}
\definecolor{FEC}{rgb}{0.5, 0.0, 0.13}

    \pgfplotsset{set layers} 
    
    \begin{tikzpicture}[scale=1]    
    
   \begin{semilogyaxis}[ 
       width=1.1\textwidth,
       height=2.1in,   
         label style={font=\small},  
           xmode=log,
          ymode=log,
        xmin=3e-3, xmax=4,
        ymin=1e-2, ymax=1.1,  
        xlabel={$i$}, 
        ylabel shift=-2ex,
        xlabel shift=-0.5ex,  
       ytick={0.001,0.01,0.1,1},
       yticklabel style={xshift=-2pt} ,
        xticklabel style={yshift=-2pt},
             grid=major,
    clip=true,
    set layers,
    z buffer=sort,
    ]
\addplot [ only marks,
    color=black,
    mark=*,
    mark layer=area,
    mark options={solid, scale=0.7},on layer=axis background] 
file {./txtData/Logspace/MatchingExpression_50bins_MSEmin/PDFs/SI08159/Emp.txt};

\addplot [color=color_LN,dashed,line width=1.2pt,mark options={solid},on layer=axis foreground] 
file {./txtData/Logspace/MatchingExpression_50bins_MSEmin/PDFs/SI08159/LN.txt};

\addplot [color=color_GG,dashed,line width=1.2pt,mark options={solid},on layer=axis foreground] 
file {./txtData/Logspace/MatchingExpression_50bins_MSEmin/PDFs/SI08159/GG.txt};

\addplot [color=color_LR,dashed,line width=1.2pt,mark options={solid},on layer=axis foreground] 
file {./txtData/Logspace/MatchingExpression_50bins_MSEmin/PDFs/SI08159/LR.txt};

    \end{semilogyaxis}


    \node [coordinate](input) {};

    \end{tikzpicture}
\end{subfigure}
\begin{subfigure}[t]{0.32\linewidth}
    \centering
    \vspace{-5.1cm}
    \hspace{-0.95cm}
    \resizebox{0.52\linewidth}{!}{
            \usetikzlibrary{arrows,decorations.markings}
    \usetikzlibrary{calc,arrows}

    \begin{tikzpicture}[scale=1]    
    
   \begin{axis}[ 
       width=1.05\textwidth,
       height=1.85in,   
          label style={font=\large},
         tick label style={font=\large},
        xmin=0.4, xmax=1.5,
        ymin=0.4, 
        ymax=1.1,  
        yticklabel style={xshift=-0pt} ,
        xticklabel style={yshift=-2pt},
        ytick={0.4,0.6,0.8,1},
        xtick={0.4,0.7,1,1.3},
         legend style = {at={(0.0,0.04)}, anchor=south,   font=\small, legend columns=4},
        legend entries={$\hat f_I(i_l)$ \hspace{2ex}, $f_I(i_l;\boldsymbol\theta_\text{LN})$ \hspace{2ex}, $f_I(i_l;\boldsymbol\theta_\text{GG})$ \hspace{2ex}, $f_I(i_l;\boldsymbol\theta_\text{LNR})$ \hspace{2ex}},
        legend to name={GlobalLegendPDF}, 
          grid=major,
          axis background/.style={fill=white}  
    ]

\addplot [ only marks,
    color=black,
    mark=*,
    mark layer=area,
    mark options={solid, scale=0.7},on layer=axis background] 
file {./txtData/Logspace/MatchingExpression_50bins_MSEmin/PDFs/SI0174/Emp.txt};

\addplot [color=color_LN,dashed,line width=1.2pt,mark options={solid},on layer=axis foreground] 
file {./txtData/Logspace/MatchingExpression_50bins_MSEmin/PDFs/SI0174/LN.txt};

\addplot [color=color_GG,dashed,line width=1.2pt,mark options={solid},on layer=axis foreground] 
file {./txtData/Logspace/MatchingExpression_50bins_MSEmin/PDFs/SI0174/GG.txt};

\addplot [color=color_LR,dashed,line width=1.2pt,mark options={solid},on layer=axis foreground] 
file {./txtData/Logspace/MatchingExpression_50bins_MSEmin/PDFs/SI0174/LR.txt};
   
    \end{axis}


    \node [coordinate](input) {};

    \end{tikzpicture}
    }
\end{subfigure}
\hfill
\begin{subfigure}[t]{0.32\linewidth}
    \centering
    \vspace{-5.1cm}
    \hspace{-1.15cm}
    \resizebox{0.52\linewidth}{!}{
            \usetikzlibrary{arrows,decorations.markings}
    \usetikzlibrary{calc,arrows}

    \begin{tikzpicture}[scale=1]    
    
   \begin{axis}[ 
       width=1.05\textwidth,
       height=1.85in,   
       label style={font=\large},
         tick label style={font=\large},
        xmin=0.2, xmax=1.2,
        ymin=0.4, 
        ymax=0.9,  
        yticklabel style={xshift=-0pt} ,
        xticklabel style={yshift=-2pt},
        ytick={0.4,0.6,0.8},
        xtick={0.3,0.6,0.9,1.2},
          grid=major,
          axis background/.style={fill=white}  
    ]
\addplot [ only marks,
    color=black,
    mark=*,
    mark layer=area,
    mark options={solid, scale=0.7},on layer=axis background] 
file {./txtData/Logspace/MatchingExpression_50bins_MSEmin/PDFs/SI0447/Emp.txt};

\addplot [color=color_LN,dashed,line width=1.2pt,mark options={solid},on layer=axis foreground] 
file {./txtData/Logspace/MatchingExpression_50bins_MSEmin/PDFs/SI0447/LN.txt};

\addplot [color=color_GG,dashed,line width=1.2pt,mark options={solid},on layer=axis foreground] 
file {./txtData/Logspace/MatchingExpression_50bins_MSEmin/PDFs/SI0447/GG.txt};

\addplot [color=color_LR,dashed,line width=1.2pt,mark options={solid},on layer=axis foreground] 
file {./txtData/Logspace/MatchingExpression_50bins_MSEmin/PDFs/SI0447/LR.txt};
   
    \end{axis}


    \node [coordinate](input) {};

    \end{tikzpicture}
    }
\end{subfigure}
\hfill
\begin{subfigure}[t]{0.32\linewidth}
     \vspace{-3.5cm}
   \hspace{2.35cm} 
    \resizebox{0.52\linewidth}{!}{
            \usetikzlibrary{arrows,decorations.markings}
    \usetikzlibrary{calc,arrows}

    \begin{tikzpicture}[scale=1]    
    
   \begin{axis}[ 
       width=1.05\textwidth,
       height=1.85in,   
         label style={font=\large},
         tick label style={font=\large},
        xmin=0.1, xmax=1,
        ymin=0.4, 
        ymax=1,  
        yticklabel style={xshift=-2pt} ,
        xticklabel style={yshift=-2pt},
        ytick={0.4,0.6,0.8,1},
        xtick={0.1,0.4,0.7,1},
          grid=major,
          axis background/.style={fill=white}  
    ]

\addplot [ only marks,
    color=black,
    mark=*,
    mark layer=area,
    mark options={solid, scale=0.7},on layer=axis background] 
file {./txtData/Logspace/MatchingExpression_50bins_MSEmin/PDFs/SI08159/Emp.txt};

\addplot [color=color_LN,dashed,line width=1.2pt,mark options={solid},on layer=axis foreground] 
file {./txtData/Logspace/MatchingExpression_50bins_MSEmin/PDFs/SI08159/LN.txt};

\addplot [color=color_GG,dashed,line width=1.2pt,mark options={solid},on layer=axis foreground] 
file {./txtData/Logspace/MatchingExpression_50bins_MSEmin/PDFs/SI08159/GG.txt};

\addplot [color=color_LR,dashed,line width=1.2pt,mark options={solid},on layer=axis foreground] 
file {./txtData/Logspace/MatchingExpression_50bins_MSEmin/PDFs/SI08159/LR.txt};

    \end{axis}


    \node [coordinate](input) {};

    \end{tikzpicture}
    }
\end{subfigure}
\vspace{-0.5cm}
\caption{Empirical PDFs compared with the fitted LN, GG, and LNR PDFs for three aggregated vectors with $\mathrm{SI}=0.174$ (left), $\mathrm{SI}=0.447$ (middle), and $\mathrm{SI}=0.816$ (right). The upper half shows the results obtained with distribution parameters estimated by minimizing the KL divergence, whereas the lower half shows the corresponding results obtained by minimizing the MSE. }
\label{Fig:PDF_comparison}
\end{figure*}
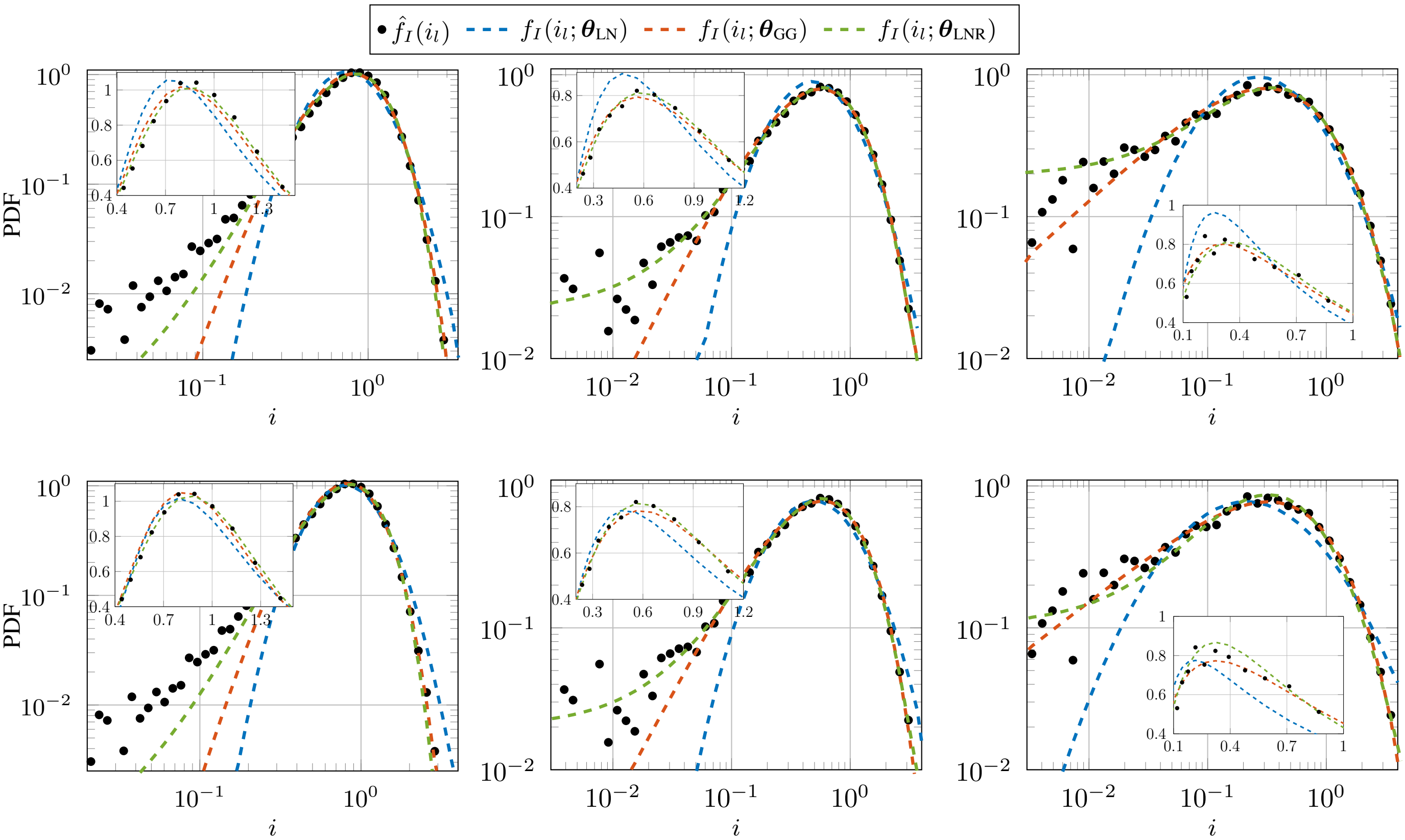

KL divergence and MSE summarize the goodness of fit with a single number, but they do not reveal where in the distribution the discrepancy is located (peak or tails). 
Fig.~\ref{Fig:PDF_comparison} therefore shows the empirical PDF together with the LN, GG, and LNR fits obtained under both estimation criteria for three aggregated vectors with $\text{SI}=0.174$, $\text{SI}=0.447$, and $\text{SI}=0.816$. To cover the considered SI range, one vector is selected in each of its low, intermediate, and high parts. Within each part, the vector with the largest number of independent samples $N/L$ is chosen, which gives the best resolution of the left tail ($N/L=133281$, $40985$, and $23248$, respectively).
The columns correspond to the selected SI values, and the upper and lower rows to KL and MSE minimization, respectively. Both axes are logarithmic to highlight the tails of the distributions, while the insets use linear axes to provide a clearer view of the PDF peaks.

For $\mathrm{SI}=0.174$,  LNR and GG describe the peak and the right tail similarly well, whereas LN overestimates the peak and shifts it toward lower irradiance. In the left tail, all three models underestimate the empirical PDF: LNR is the closest, but still falls below the measurements for $i\lesssim 0.3$, while GG and LN decay considerably faster. At $\mathrm{SI}=0.447$, LNR follows the empirical left tail down to $i\approx 10^{-2}$, whereas GG falls below the data for $i\lesssim 0.1$ and LN even earlier. Around the peak and in the right tail, GG and LNR are again similar and both outperform LN. For $\mathrm{SI}=0.816$, GG and LNR both reproduce the flatter left tail, while LN underestimates it by more than an order of magnitude. At all three SI values, LN also overestimates the far right tail. Below $i\approx 10^{-2}$, the empirical points scatter because the corresponding bins contain only a few samples, so differences in that region should not be overinterpreted.  A possible contributor to the discrepancy in the left tail is that $I$ is the fiber-coupled power. Residual pointing errors and wavefront distortions reduce the coupling efficiency into the fiber and thus introduce additional fades on top of the turbulence-induced fluctuations. None of the three models accounts for this mechanism. Its relative impact is expected to be largest at low SI, where turbulence-induced fading is weakest, consistent with the left-tail discrepancy being most pronounced at $\mathrm{SI}=0.174$.
MSE-based estimation generally yields a closer match around the peak.

\subsection{Moments}
\label{Sec:ResultsMoments}

\begin{figure*}[t!]
    \centering

    \begin{subfigure}[t]{0.48\textwidth}
        \centering
        \vspace{0pt}

        \pgfplotsset{compat=1.17}
\usetikzlibrary{arrows,decorations.markings}
\usetikzlibrary{calc,arrows}

\begin{tikzpicture}[scale=1]    


\begin{axis}[ 
    width=1\textwidth,
    height=1.6in,   
     label style={font=\small},
    tick label style={font=\small},
     xmin=0.13, xmax=1.02,
    ymin=0.13, ymax=1.75,  
    ylabel shift=0.3ex,
     ylabel={SI},
     xlabel={SI (empirical)},
    xtick={0.2,0.3,0.4,0.5,0.6,0.7,0.8,0.9,1},
    xticklabels={0.2,0.3,0.4,0.5,0.6,0.7,0.8,0.9,1},
    ytick={0.25,0.5,0.75,1,1.25,1.5,1.75},
    yticklabels={0.25,0.5,0.75,1,1.25,1.5,1.75}, 
    grid=major,
    grid style={dashed,lightgray!75},
      name=bottomaxis
]



\addplot [color=color_LN!100!white,
    only marks,
    mark=square,
    mark options={solid, scale=0.7,line width=1pt}] 
file {./txtData/Logspace/MatchingExpression_50bins_KLmin/SI/LN.txt}; 

\addplot [color=color_GG!100!white,
    only marks, mark=square,
    mark options={solid, scale=0.7,line width=1pt}] 
file {./txtData/Logspace/MatchingExpression_50bins_KLmin/SI/GG.txt};

\addplot [color=color_LR!100!white,
    only marks, mark=square,
    mark options={solid, scale=0.7,line width=1pt}] 
file {./txtData/Logspace/MatchingExpression_50bins_KLmin/SI/LR.txt};




\addplot[
    color=black,
    line width=1pt,
    no markers,
] coordinates {
    (0,0) (2,2)
};

\end{axis} 


\end{tikzpicture}

        \vspace{-0.7em}

        \pgfplotsset{compat=1.17}
\usetikzlibrary{arrows,decorations.markings}
\usetikzlibrary{calc,arrows}

\begin{tikzpicture}[scale=1]    


\begin{axis}[ 
    width=1\textwidth,
    height=1.6in,   
     label style={font=\small},
    tick label style={font=\small},
     xmin=0.2, xmax=2.7,
    ymin=0.2, ymax=3.5,  
    ylabel shift=0.5ex,
     ylabel={$\mathrm{Sk}$},
     xlabel={$\mathrm{Sk}$ (empirical)},
    xtick={0.5,1,1.5,2,2.5},
    xticklabels={0.5,1,1.5,2,2.5},
    ytick={0.5,1,1.5,2,2.5,3,3.5},
    yticklabels={0.5,1,1.5,2,2.5,3,3.5},
    grid=major,
    grid style={dashed,lightgray!75},
      name=bottomaxis
]



\addplot [color=color_LN!100!white,
    only marks,
    mark=square,
    mark options={solid, scale=0.7,line width=1pt}] 
file {./txtData/Logspace/MatchingExpression_50bins_KLmin/Skewness/LN.txt}; 

\addplot [color=color_GG!100!white,
    only marks, mark=square,
    mark options={solid, scale=0.7,line width=1pt}] 
file {./txtData/Logspace/MatchingExpression_50bins_KLmin/Skewness/GG.txt};

\addplot [color=color_LR!100!white,
    only marks, mark=square,
    mark options={solid, scale=0.7,line width=1pt}] 
file {./txtData/Logspace/MatchingExpression_50bins_KLmin/Skewness/LR.txt}; 




\addplot[
    color=black,
    line width=1pt,
    no markers,
] coordinates {
    (0,0) (4,4)
};




\end{axis} 


\end{tikzpicture}

        \vspace{-0.3em}

        \pgfplotsset{compat=1.17}
\usetikzlibrary{arrows,decorations.markings}
\usetikzlibrary{calc,arrows}

\begin{tikzpicture}[scale=1]    


\begin{axis}[ 
    width=1\textwidth,
    height=1.6in,   
     label style={font=\small},
    tick label style={font=\small},
     xmin=2.5, xmax=15,
    ymin=2, ymax=20,  
    ylabel shift=0.5ex,
     ylabel={Ku},
     xlabel={Ku (empirical)},
    xtick={2,4,6,8,10,12,14},
    xticklabels={2,4,6,8,10,12,14}, 
    ytick={5,10,15,20},
    yticklabels={5,10,15,20},
    grid=major,
    grid style={dashed,lightgray!75},
      name=bottomaxis
]



\addplot [color=color_LN!100!white,
    only marks,
    mark=square,
    mark options={solid, scale=0.7,line width=1pt}] 
file {./txtData/Logspace/MatchingExpression_50bins_KLmin/Kurtosis/LN.txt}; 

\addplot [color=color_GG!100!white,
    only marks, mark=square,
    mark options={solid, scale=0.7,line width=1pt}] 
file {./txtData/Logspace/MatchingExpression_50bins_KLmin/Kurtosis/GG.txt};

\addplot [color=color_LR!100!white,
    only marks, mark=square,
    mark options={solid, scale=0.7,line width=1pt}] 
file {./txtData/Logspace/MatchingExpression_50bins_KLmin/Kurtosis/LR.txt};







\addplot[
    color=black,
    line width=1pt,
    no markers,
] coordinates {
    (2,2) (20,20)
};

\end{axis} 


\end{tikzpicture}

        \caption{Parameters estimated by minimizing the KL divergence.}
        \label{FigKLmin_moments}
    \end{subfigure}
    \hfill
    \begin{subfigure}[t]{0.48\textwidth}
        \centering
        \vspace{0pt}

        \pgfplotsset{compat=1.17}
\usetikzlibrary{arrows,decorations.markings}
\usetikzlibrary{calc,arrows}

\begin{tikzpicture}[scale=1]    


\begin{axis}[ 
    width=1\textwidth,
    height=1.6in,   
     label style={font=\small},
    tick label style={font=\small},
     xmin=0.13, xmax=1.02,
    ymin=0.13, ymax=1.75,  
    ylabel shift=0.5ex,
     ylabel={SI},
     xlabel={SI (empirical)},
    xtick={0.2,0.3,0.4,0.5,0.6,0.7,0.8,0.9,1},
    xticklabels={0.2,0.3,0.4,0.5,0.6,0.7,0.8,0.9,1},
    ytick={0.25,0.5,0.75,1,1.25,1.5,1.75},
    yticklabels={0.25,0.5,0.75,1,1.25,1.5,1.75}, 
    grid=major,
    grid style={dashed,lightgray!75},
      name=bottomaxis
]



\addplot [color=color_LN!100!white,
    only marks,
    mark=square,
    mark options={solid, scale=0.7,line width=1pt}] 
file {./txtData/Logspace/MatchingExpression_50bins_MSEmin/SI/LN.txt}; 

\addplot [color=color_GG!100!white,
    only marks, mark=square,
    mark options={solid, scale=0.7,line width=1pt}] 
file {./txtData/Logspace/MatchingExpression_50bins_MSEmin/SI/GG.txt};

\addplot [color=color_LR!100!white,
    only marks, mark=square,
    mark options={solid, scale=0.7,line width=1pt}] 
file {./txtData/Logspace/MatchingExpression_50bins_MSEmin/SI/LR.txt};

\addplot[
    color=black,
    line width=1pt,
    no markers,
] coordinates {
    (0,0) (2,2)
};

\end{axis} 


\end{tikzpicture}

        \vspace{-0.7em}

        \pgfplotsset{compat=1.17}
\usetikzlibrary{arrows,decorations.markings}
\usetikzlibrary{calc,arrows}

\begin{tikzpicture}[scale=1]    


\begin{axis}[ 
    width=1\textwidth,
    height=1.6in,   
     label style={font=\small},
    tick label style={font=\small},
     xmin=0.2, xmax=2.7,
    ymin=0.2, ymax=3.5,  
    ylabel shift=0.5ex,
    ylabel={$\mathrm{Sk}$},
     xlabel={$\mathrm{Sk}$ (empirical)},
    xtick={0.5,1,1.5,2,2.5},
    xticklabels={0.5,1,1.5,2,2.5},
    ytick={0.5,1,1.5,2,2.5,3,3.5},
    yticklabels={0.5,1,1.5,2,2.5,3,3.5},
    grid=major,
    grid style={dashed,lightgray!75},
      name=bottomaxis
]



\addplot [color=color_LN!100!white,
    only marks,
    mark=square,
    mark options={solid, scale=0.7,line width=1pt}] 
file {./txtData/Logspace/MatchingExpression_50bins_MSEmin/Skewness/LN.txt}; 

\addplot [color=color_GG!100!white,
    only marks, mark=square,
    mark options={solid, scale=0.7,line width=1pt}] 
file {./txtData/Logspace/MatchingExpression_50bins_MSEmin/Skewness/GG.txt};

\addplot [color=color_LR!100!white,
    only marks, mark=square,
    mark options={solid, scale=0.7,line width=1pt}] 
file {./txtData/Logspace/MatchingExpression_50bins_MSEmin/Skewness/LR.txt};

\addplot[
    color=black,
    line width=1pt,
    no markers,
] coordinates {
    (0,0) (4,4)
};

\end{axis} 


\end{tikzpicture}

        \vspace{-0.3em}

        \pgfplotsset{compat=1.17}
\usetikzlibrary{arrows,decorations.markings}
\usetikzlibrary{calc,arrows}

\begin{tikzpicture}[scale=1]    


\begin{axis}[ 
    width=1\textwidth,
    height=1.6in,   
     label style={font=\small},
    tick label style={font=\small},
     xmin=2.5, xmax=15,
    ymin=2, ymax=20,  
    ylabel shift=0.5ex,
     ylabel={Ku},
     xlabel={Ku (empirical)},
    xtick={2,4,6,8,10,12,14},
    xticklabels={2,4,6,8,10,12,14}, 
    ytick={5,10,15,20},
    yticklabels={5,10,15,20},
    grid=major,
    grid style={dashed,lightgray!75},
      name=bottomaxis
]



\addplot [color=color_LN!100!white,
    only marks,
    mark=square,
    mark options={solid, scale=0.7,line width=1pt}] 
file {./txtData/Logspace/MatchingExpression_50bins_MSEmin/Kurtosis/LN.txt}; 

\addplot [color=color_GG!100!white,
    only marks, mark=square,
    mark options={solid, scale=0.7,line width=1pt}] 
file {./txtData/Logspace/MatchingExpression_50bins_MSEmin/Kurtosis/GG.txt};

\addplot [color=color_LR!100!white,
    only marks, mark=square,
    mark options={solid, scale=0.7,line width=1pt}] 
file {./txtData/Logspace/MatchingExpression_50bins_MSEmin/Kurtosis/LR.txt};

\addplot[
    color=black,
    line width=1pt,
    no markers,
] coordinates {
    (2,2) (20,20)
};

\end{axis} 


\end{tikzpicture}

        \caption{Parameters estimated by minimizing the MSE.}
        \label{FigMSEmin_moments}
    \end{subfigure}
    \caption{Moments computed from the binned LN, GG, and LNR distributions versus their empirical counterparts, all obtained via~\eqref{eq:moments_binned}. The top, middle, and bottom rows show $\mathrm{SI}_\text{b}$, $\mathrm{Sk}_\text{b}$, and $\mathrm{Ku}_\text{b}$, respectively. In the left column, the distribution parameters are estimated by minimizing the KL divergence; in the right column, by minimizing the MSE. The diagonal lines have unit slope and indicate perfect agreement with the empirical data.}
    \label{FigMomentsComparison}
\end{figure*}
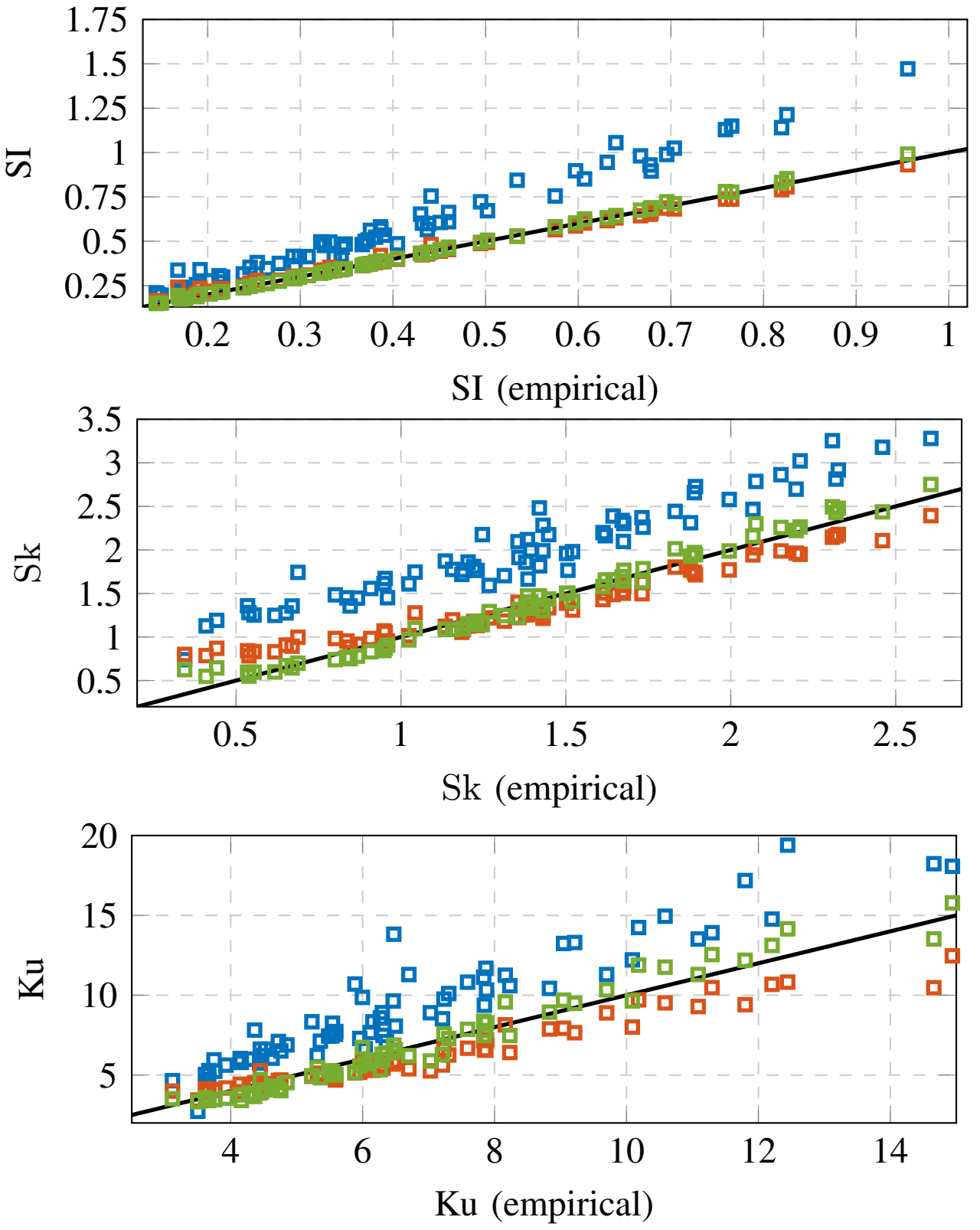
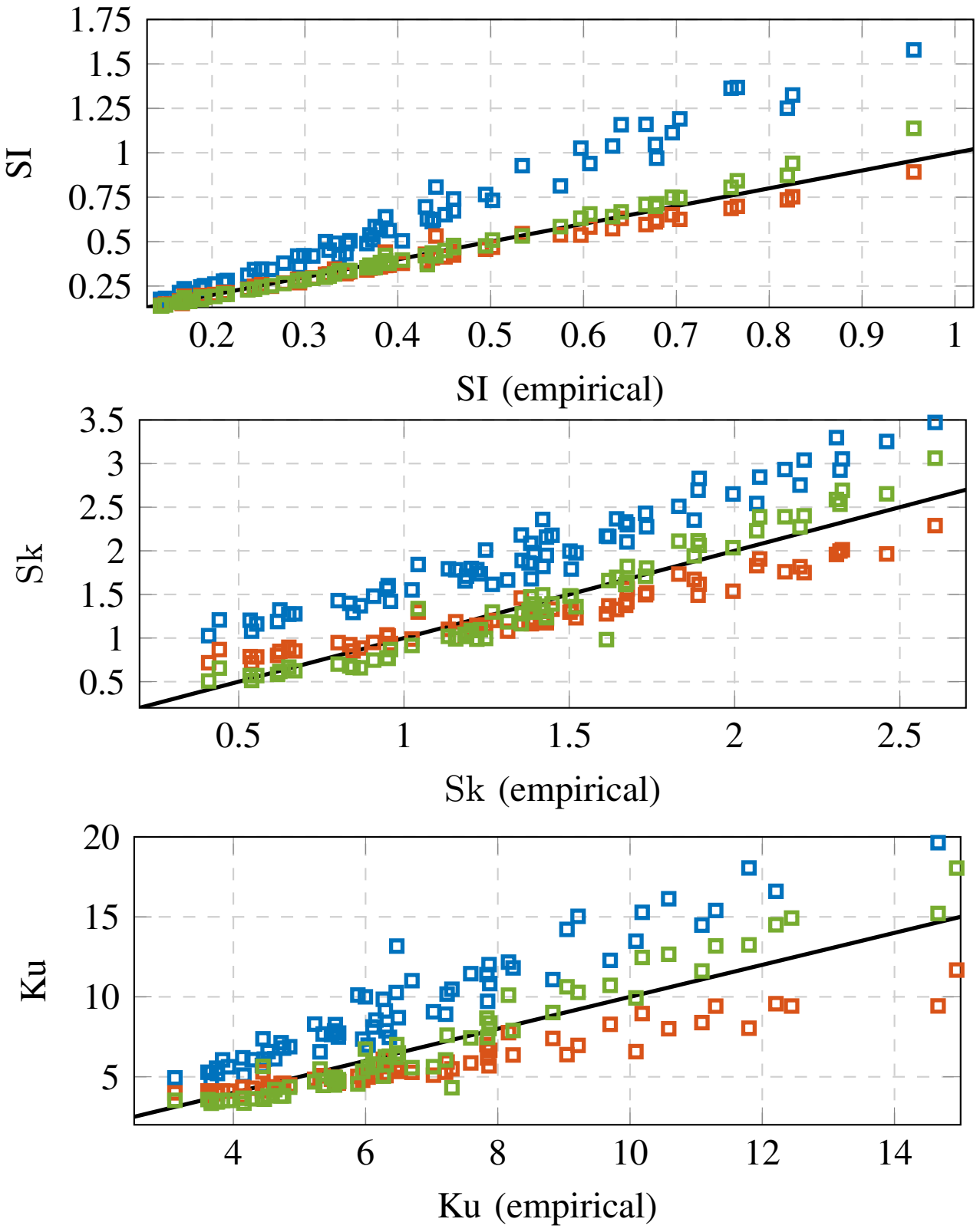

KL divergence and the MSE quantify the overall discrepancy between the empirical and analytical PDFs, but do not show how accurately each distribution captures specific statistical properties of the irradiance fluctuations. 
To complement the goodness-of-fit analysis, this subsection compares three statistical quantities, defined in Sec.~\ref{Sec:Preliminaries}, computed from the empirical data and from each fitted distribution: SI, skewness, and kurtosis.
SI characterizes the relative strength of irradiance fluctuations, while skewness and kurtosis characterize the asymmetry and tail heaviness of the distribution, respectively. 

All three quantities are computed from the bin probabilities of each distribution, over the bins introduced in Sec.~\ref{Sec:BinningBasedAnalysis} and after undersampling. Let $p_l$ denote the bin probabilities of a given distribution, i.e., $\hat p_l$ for the empirical one and $p_l(\boldsymbol\theta^\star)$ for the fitted ones, both defined in Sec.~\ref{Sec:BinningBasedAnalysis} and summing to one. The fitted moments are therefore those of the model truncated to the measured range $[i_\text{min},i_\text{max}]$ and discretized on the bins. The mean and central moments are
\begin{equation}
\mu=\sum_{l=1}^{B} i_l\,p_l,\qquad
M_r=\sum_{l=1}^{B} (i_l-\mu)^r\,p_l,
\end{equation}
and the three quantities are
\begin{equation}
\mathrm{SI}_\text{b}=\frac{M_2}{\mu^2},\qquad
\mathrm{Sk}_\text{b}=\frac{M_3}{M_2^{3/2}},\qquad
\mathrm{Ku}_\text{b}=\frac{M_4}{M_2^2},
\label{eq:moments_binned}
\end{equation}
\noindent where the subscript b indicates that the quantities are computed from the binned distributions. Since the empirical and the fitted distributions are treated identically, the comparison is fair. 
The empirical $\mathrm{SI}_\text{b}$ differs slightly from $\widehat{\mathrm{SI}}(\boldsymbol{A})$ in~\eqref{eq:SI_empirical}, which is computed from all samples of the aggregated vector.

As SI increases, the distribution is expected to become more asymmetric and heavier-tailed, i.e., both the skewness and the kurtosis are expected to increase: stronger irradiance fluctuations can produce high-intensity peaks far above the mean, whereas deep fades can only bring the irradiance down to zero, so the right tail extends further than the left one.
Accurately reproducing these higher-order statistics is particularly relevant for FSO links, as tail behavior directly determines the fade probability.

Fig.~\ref{FigMomentsComparison} compares $\mathrm{SI}_\text{b}$ (top row), $\mathrm{Sk}_\text{b}$ (middle row), and $\mathrm{Ku}_\text{b}$ (bottom row) of each fitted distribution with the corresponding empirical values, for parameters estimated by minimizing the KL divergence (left column) and the MSE (right column). Points on the diagonal indicate perfect agreement with the empirical value, and points above or below it indicate an overestimation or underestimation of the corresponding moment, respectively.

\textit{SI}: The SI of GG and LNR remains close to the diagonal (the SI of the empirical PDF) over the entire range, with LNR slightly overestimating it for $\mathrm{SI}>0.6$ under MSE-based estimation. In contrast, the SI of LN increasingly overestimates the empirical one, deviating substantially above an empirical SI of approximately $0.2$--$0.3$ under both criteria.

\textit{Skewness}: With KL-based estimation, LNR follows the diagonal most closely across almost the entire range, followed closely by GG. With MSE-based estimation, LNR tends to overestimate the highest skewness values ($\mathrm{Sk}>1.5$), where GG lies closer to the diagonal. Under both criteria, LN systematically overestimates the skewness.

\textit{Kurtosis}: For low empirical values (3--6), GG and LNR lie close to the diagonal, whereas LN consistently overestimates kurtosis, in line with its known limitation in capturing the tail behavior of the irradiance distribution\cite[Sec.~9.9]{And05},~\cite{OFC2026, Churnside:89}. For higher values ($>6$), GG underestimates the kurtosis under both criteria. LNR remains close to the diagonal when the parameters are estimated by minimizing the KL divergence, whereas with MSE-based estimation it tends to overestimate the highest kurtosis values.

These deviations of LN are a direct consequence of its single parameter. For LN, the SI, the skewness, and the kurtosis are all increasing functions of $\sigma_\text{LN}^2$: with $\text{SI}=\exp(\sigma_\text{LN}^2)-1$ from~\eqref{eq:SI_LN}, $\mathrm{Sk}=(\text{SI}+3)\sqrt{\text{SI}}$ and $\mathrm{Ku}=(1+\text{SI})^4+2(1+\text{SI})^3+3(1+\text{SI})^2-3$. When the fit selects $\sigma_\text{LN}^2$ to match the shape of the empirical PDF, in particular its left tail, rather than its variance, all three moments move together and are overestimated. GG and LNR, in contrast, have a second parameter, which allows them to match the shape of the PDF without being tied to a single SI value (Sec.~\ref{Sec:StudiedDistributions}). The overestimation of the skewness and kurtosis by LN is therefore not a fitting artifact, but a structural limitation of the model.

The three analyses above (Figs.~\ref{FigKLvsMSEcomparison}, \ref{Fig:PDF_comparison}, and~\ref{FigMomentsComparison}) lead to consistent conclusions. LN yields the largest errors in both goodness-of-fit metrics and overestimates SI, skewness, and kurtosis, with moment discrepancies that grow with SI. 
GG and LNR describe the data substantially better, with lower KL divergence and MSE and moments closer to the empirical ones. LNR achieves the lowest KL divergence and MSE over most of the considered SI range, while GG slightly outperforms it for the few vectors with $\text{SI}>0.8$.
 In the left tail, LNR is the closest model, although at low SI all three models underestimate the empirical PDF (Fig.~\ref{Fig:PDF_comparison}). With KL-based estimation, LNR is also the only model that remains close to the empirical SI, skewness, and kurtosis across the full range, indicating that it better captures the shape of the distribution beyond its first two moments. With MSE-based estimation, the fits match the empirical PDF more closely around the peak, since the MSE penalizes absolute differences (Sec.~\ref{Sec:Preliminaries}), which are largest where the density is large. However, both GG and LNR then deviate from the highest skewness and kurtosis values, in opposite directions.


\section{Conclusions}
\label{Sec:Conclusions}
    In this paper, we presented an experimental study of turbulence-induced irradiance fluctuations over a 4.6-km FSO link deployed above a dense urban area, focusing on the weak turbulence regime with SI values in the range $0.13 < \text{SI} \leq 1$. Using a new data-processing methodology, two goodness-of-fit metrics (KL divergence and MSE), and a comparison of the SI, skewness, and kurtosis, we showed that the LN distribution, despite its widespread use in this regime, fails to accurately capture the empirical irradiance distribution, whereas the GG and LNR distributions provide substantially better agreement with the experimental data. In particular, LNR achieves the closest agreement over most of the considered SI range, while GG slightly outperforms it for $\text{SI}>0.8$. Moreover, LNR reproduces the empirical kurtosis across the full range with KL-based estimation, whereas GG underestimates it as SI increases, indicating that LNR better captures the tail behavior.
        
   Since the fade and outage probability is governed by the left tail of the irradiance distribution, a quantitative outage analysis based on these models is an important direction for future work, particularly because, at low SI, all three models underestimate the empirical left tail. Future work also includes extending the measurement campaign to longer periods.
   In addition, measurements with a free-space power meter, without fiber coupling, will allow atmospheric fading to be separated from fiber-coupling effects. The existing dataset can also be further exploited to investigate temporal fading dynamics, such as the statistics of the coherence time, as well as the relationship between scintillation and atmospheric conditions.

\section*{ACKNOWLEDGEMENTS} 
The authors thank Aircision B.V., particularly N. Kaai, R. Blok, and A. Kotilis, for their support in setting up the Reid Photonloop FSO testbed at the HTC, and Prof. E. Tangdiongga for his key contributions to the testbed.

\bibliographystyle{IEEEtran}
\bibliography{references}

\begin{thebibliography}{10}
\providecommand{\url}[1]{#1}
\csname url@samestyle\endcsname
\providecommand{\newblock}{\relax}
\providecommand{\bibinfo}[2]{#2}
\providecommand{\BIBentrySTDinterwordspacing}{\spaceskip=0pt\relax}
\providecommand{\BIBentryALTinterwordstretchfactor}{4}
\providecommand{\BIBentryALTinterwordspacing}{\spaceskip=\fontdimen2\font plus
\BIBentryALTinterwordstretchfactor\fontdimen3\font minus \fontdimen4\font\relax}
\providecommand{\BIBforeignlanguage}[2]{{%
\expandafter\ifx\csname l@#1\endcsname\relax
\typeout{** WARNING: IEEEtran.bst: No hyphenation pattern has been}%
\typeout{** loaded for the language `#1'. Using the pattern for}%
\typeout{** the default language instead.}%
\else
\language=\csname l@#1\endcsname
\fi
#2}}
\providecommand{\BIBdecl}{\relax}
\BIBdecl

\bibitem{AdvantFSO}
E.~Farooq, A.~Sahu, and S.~K. Gupta, ``{Survey on FSO Communication System---Limitations and Enhancement Techniques},'' in \emph{{Opt. Wireless Technol.}}, ser. Lecture Notes in Electrical Engineering, S.~C. Sharma, A.~K. Dutta, and P.~K. Verma, Eds., vol. 472.\hskip 1em plus 0.5em minus 0.4em\relax Springer Singapore, Feb. 2018, pp. 255--264.

\bibitem{And05}
L.~C. Andrews and R.~L. Phillips, \emph{Laser Beam Propagation through Random Media}, 2nd~ed.\hskip 1em plus 0.5em minus 0.4em\relax Bellingham, WA, USA: SPIE, Sept. 2005.

\bibitem{Phillips:81}
R.~L. Phillips and L.~C. Andrews, ``{Measured Statistics of Laser-light Scattering in Atmospheric Turbulence},'' \emph{J. Opt. Soc. Am.}, vol.~71, no.~12, pp. 1440--1445, Dec. 1981.

\bibitem{Farid2007}
A.~A. Farid and S.~Hranilovic, ``{Outage Capacity Optimization for Free-Space Optical Links With Pointing Errors},'' \emph{J. Lightw. Technol.}, vol.~25, no.~7, pp. 1702--1710, July 2007.

\bibitem{Paper_using_LN}
M.~T. Dabiri and S.~M.~S. Sadough, ``{Performance Analysis of All-Optical Amplify and Forward Relaying Over Log-normal FSO Channels},'' \emph{J. Opt. Commun. Netw.}, vol.~10, no.~2, pp. 79--89, Feb. 2018.

\bibitem{ESMAIL2021}
M.~A. Esmail, ``{Experimental Performance Evaluation of Weak Turbulence Channel Models for FSO Links},'' \emph{Opt. Commun.}, vol. 486, May 2021, {Art. no. 126776}.

\bibitem{Nazari2016}
Z.~Nazari, A.~Gholami, Z.~Vali, M.~Sedghi, and Z.~Ghassemlooy, ``{Experimental Investigation of Scintillation Effect on FSO Channel},'' in \emph{2016 24th Iranian Conf. Electr. Eng. (ICEE)}, May 2016, {Shiraz, Iran}.

\bibitem{VerticalLink_UMA}
C.~Álvarez Roa, M.~Álvarez Roa, F.~J. Martín-Vega, M.~Castillo-Vázquez, T.~Raddo, and A.~Jurado-Navas, ``{Performance Analysis of a Vertical FSO Link with Energy Harvesting Strategy},'' \emph{Sensors}, vol.~22, no.~15, July 2022, {Art. no. 5684}.

\bibitem{Experimental_1km}
D.~T. Wayne, R.~L. Phillips, L.~C. Andrews, T.~Leclerc, P.~Sauer, and J.~Stryjewski, ``{Comparing the Log-Normal and Gamma-Gamma Model to Experimental Probability Density Functions of Aperture Averaging Data},'' in \emph{Free-Space Laser Commun. X}, vol. 7814.\hskip 1em plus 0.5em minus 0.4em\relax SPIE, Aug. 2010.

\bibitem{AlH01}
M.~A. Al-Habash, L.~C. Andrews, and R.~L. Phillips, ``{Mathematical Model for the Irradiance Probability Density Function of a Laser Beam Propagating Through Turbulent Media},'' \emph{Opt. Eng.}, vol.~40, no.~8, pp. 1554--1562, Aug. 2001.

\bibitem{Jur11}
A.~Jurado-Navas, J.~M. Garrido-Balsells, J.~F. Paris, and A.~Puerta-Notario, ``{A Unifying Statistical Model for Atmospheric Optical Scintillation},'' in \emph{Numer. Simul. Phys. Eng. Process.}, J.~Awrejcewicz, Ed.\hskip 1em plus 0.5em minus 0.4em\relax Rijeka: InTech, Sept. 2011, pp. 181--206.

\bibitem{Churnside:89}
J.~H. Churnside and R.~G. Frehlich, ``{Experimental Evaluation of Log-normally Modulated Rician and IK Models of Optical Scintillation in the Atmosphere},'' \emph{J. Opt. Soc. Am. A}, vol.~6, no.~11, pp. 1760--1766, Nov. 1989.

\bibitem{Michael2009}
S.~Michael, R.~R. Parenti, F.~G. Walther, A.~M. Volpicelli, J.~D. Moores, W.~W. Jr., and R.~Murphy, ``{Comparison of Scintillation Measurements from a 5 km Communication Link to Standard Statistical Models},'' in \emph{Atmospheric Propagation VI}, vol. 7324.\hskip 1em plus 0.5em minus 0.4em\relax SPIE, May 2009.

\bibitem{VanVlietOFC}
V.~van Vliet, M.~van~den Hout, K.~Gümüş, E.~Tangdiongga, and C.~Okonkwo, ``{5.7 Tb/s Transmission Over a 4.6 km Field-Deployed Free-Space Optical Link in Urban Environment},'' in \emph{2025 Opt. Fiber Commun. Conf. (OFC)}, Mar. 2025, {San Francisco, CA, USA}.

\bibitem{VanVlietECOC}
------, ``{Experimental Investigation of Availability in a 4.6 km Terrestrial Urban Coherent Free-Space Optical Communications Link},'' in \emph{2025 Eur. Conf. Opt. Commun. (ECOC)}, Sept. 2025, {Copenhagen, Denmark}.

\bibitem{LNR_PDF}
J.~H. Churnside and S.~F. Clifford, ``{Log-Normal Rician Probability-Density Function of Optical Scintillations in the Turbulent Atmosphere},'' \emph{J. Opt. Soc. Am. A}, vol.~4, no.~10, pp. 1923--1930, Oct. 1987.

\bibitem{LNR_Table}
R.~J. Hill, R.~G. Frehlich, and W.~D. Otto, ``{The Probability Distribution of Irradiance Scintillation},'' Environmental Technology Laboratory, NOAA, Boulder, CO, USA, NOAA Tech. Memo. ERL ETL-274, Jan. 1997.

\bibitem{Miao2022JLT}
M.~Miao and X.~Li, ``{Performance Analysis of {FSO} Systems Over a Lognormal-{Rician} Turbulence Channel With Generalized Pointing Errors},'' \emph{J. Lightw. Technol.}, vol.~40, no.~13, pp. 4206--4216, July 2022.

\bibitem{Miao2020Access}
------, ``{Parameter Estimation of the Lognormal-{Rician} Channel Model Using Saddlepoint Approximation},'' \emph{IEEE Access}, vol.~8, pp. 152\,924--152\,931, Aug. 2020.

\bibitem{HranilovicMarkov}
A.~Mostafa and S.~Hranilovic, ``{Channel Measurement and Markov Modeling of an Urban Free-Space Optical Link},'' \emph{J. Opt. Commun. Netw.}, vol.~4, no.~10, pp. 836--846, Oct. 2012.

\bibitem{Epple2011}
B.~Epple, H.~Henniger, S.~Kurz, and H.~Haan, ``{Rural Optical-Propagation Measurements},'' \emph{Radioengineering}, vol.~20, no.~1, pp. 49--54, Apr. 2011.

\bibitem{McLaren2012}
J.~R.~W. McLaren, J.~C. Thomas, J.~L. Mackintosh, K.~A. Mudge, K.~J. Grant, B.~A. Clare, and W.~G. Cowley, ``{Comparison of Probability Density Functions for Analyzing Irradiance Statistics Due to Atmospheric Turbulence},'' \emph{Appl. Opt.}, vol.~51, no.~25, pp. 5996--6002, Sept. 2012.

\bibitem{Nelson2013}
C.~Nelson, S.~Avramov-Zamurovic, O.~Korotkova, R.~Malek-Madani, R.~Sova, and F.~Davidson, ``{Probability Density Functions of Power-in-Bucket and Power-in-Fiber for an Infrared Laser Beam Propagating in the Maritime Environment},'' \emph{Appl. Opt.}, vol.~52, no.~31, pp. 7449--7461, Nov. 2013.

\bibitem{OFC2026}
C.~Álvarez Roa, Y.~C. Gültekin, V.~van Vliet, M.~van~den Hout, C.~Okonkwo, and A.~Alvarado, ``{On Irradiance Distributions for Weakly Turbulent FSO Links: Log-Normal vs. Gamma-Gamma},'' in \emph{2026 Opt. Fiber Commun. Conf. (OFC)}, Mar. 2026, {Los Angeles, CA, USA}.

\bibitem{decarlo1997kurtosis}
L.~T. DeCarlo, ``{On the Meaning and Use of Kurtosis},'' \emph{Psychol. Methods}, vol.~2, no.~3, pp. 292--307, Sept. 1997.

\bibitem{Hall1992}
P.~Hall, ``{On Global Properties of Variable Bandwidth Density Estimators},'' \emph{Ann. Statist.}, vol.~20, no.~2, pp. 762--778, June 1992.

\bibitem{silverman1986density}
B.~W. Silverman, \emph{{Density Estimation for Statistics and Data Analysis}}, ser. Monographs on Statistics and Applied Probability.\hskip 1em plus 0.5em minus 0.4em\relax London, U.K.: Chapman and Hall, Apr. 1986, no.~26.

\bibitem{Niu12}
M.~Niu, J.~Cheng, and J.~F. Holzman, ``{Terrestrial Coherent Free-Space Optical Communication Systems},'' in \emph{Optical Communication}, N.~Das, Ed.\hskip 1em plus 0.5em minus 0.4em\relax Rijeka: InTech, Oct. 2012, pp. 169--200.

\bibitem{Andrews2001LaserBS}
L.~C. Andrews, R.~L. Phillips, and C.~Y. Hopen, \emph{Laser Beam Scintillation with Applications}, ser. SPIE Press Monograph.\hskip 1em plus 0.5em minus 0.4em\relax Bellingham, WA, USA: SPIE Press, July 2001, no. PM99.

\bibitem{vanVlietThesis}
V.~van Vliet, ``{Terrestrial Free-Space Optical Communication Systems: From the Lab to the Field},'' Ph.D. dissertation, Eindhoven University of Technology, {Eindhoven, The Netherlands}, Sept. 2026.

\bibitem{JournalVincent}
V.~van Vliet, M.~van~den Hout, K.~Gümüş, E.~Tangdiongga, and C.~Okonkwo, ``{Multi-Terabit Coherent Free-Space Optical Communication Over a 4.6 km Urban Channel},'' \emph{J. Lightw. Technol.}, pp. 1--9, Mar. 2026, early access.

\bibitem{White1982}
H.~White, ``{Maximum Likelihood Estimation of Misspecified Models},'' \emph{Econometrica}, vol.~50, no.~1, pp. 1--26, Jan. 1982.

\bibitem{EntropyApprox}
D.~Lombardi and S.~Pant, ``{Nonparametric $k$-Nearest-Neighbor Entropy Estimator},'' \emph{Phys. Rev. E}, vol.~93, no.~1, Jan. 2016, {Art. no. 013310}.

\end{thebibliography}


\vspace{11pt}

\vfill

\end{document}